\documentclass[]{aastex631}

\newcommand{\pe}{\textrm{~pe}}

\newcommand{\soft}[1]{\texttt{#1}}
\newcommand{\lstchain}{\soft{cta-lstchain}}

\shorttitle{Solving Data Discrepancy}
\shortauthors{Dell'aiera et al.}
\graphicspath{{./}{figures/}}

\usepackage{rotating}
\usepackage{multirow}

\begin{document}

\title{A Comparative Study of Deep Learning Strategies to Mitigate Simulation–Data Discrepancy in Imaging Atmospheric Cherenkov Telescope Observations: A Case Study with the CTAO LST-1}

\correspondingauthor{Michaël Dell'aiera}
\email{dellaiera.michael@gmail.com}
\correspondingauthor{Cyann Plard}
\email{cyann.plard@lapp.in2p3.fr}

\author[0000-0002-5221-0240]{Michaël Dell'aiera}
\affiliation{
Laboratoire d'Annecy de Physique des Particules (LAPP),
Université Savoie Mont Blanc, CNRS/IN2P3,
9 chemin de Bellevue, 74940 Annecy, France
}
\affiliation{Université Savoie Mont Blanc, LISTIC, Annecy, 74940, France}

\author[0000-0002-4061-3800]{Cyann Plard}
\affiliation{
Laboratoire d'Annecy de Physique des Particules (LAPP),
Université Savoie Mont Blanc, CNRS/IN2P3,
9 chemin de Bellevue, 74940 Annecy, France
}

\author[0000-0002-5686-2078]{Thomas Vuillaume}
\affiliation{
Laboratoire d'Annecy de Physique des Particules (LAPP),
Université Savoie Mont Blanc, CNRS/IN2P3,
9 chemin de Bellevue, 74940 Annecy, France
}
\email{thomas.vuillaume@lapp.in2p3.fr}

\author[0000-0002-1103-130X]{Sami Caroff}
\affiliation{
Laboratoire d'Annecy de Physique des Particules (LAPP),
Université Savoie Mont Blanc, CNRS/IN2P3,
9 chemin de Bellevue, 74940 Annecy, France
}

\author{Alexandre Benoit}
\affiliation{Université Savoie Mont Blanc, LISTIC, Annecy, 74940, France}



\begin{abstract}
The Cherenkov Telescope Array Observatory is the next generation of observatories using the Imaging Atmospheric Cherenkov Technique for the study of very high energy gamma-rays. Its first instrument, the Large-Sized Telescope, is operational and has allowed the detection of new gamma-ray sources. The deployment of deep learning methods for the reconstruction of incident particle physical attributes have evinced promising outcomes when conducted on simulations. However, transferring these approaches to observational data is accompanied by challenges, as machine learning models are sensitive to domain shifts. In this paper, we investigate two approaches to mitigate domain discrepancy between training simulations and telescope acquisitions. First, we introduce Conditional Batch Normalization modules into existing deep learning architectures, allowing additional observational information to be incorporated into the network and improving its robustness to variations in the Night Sky Background light. Second, we investigate the $\gamma$-PhysNet-Prime, a Transformer-based architecture leveraging masked auto-encoding pre-training to learn more general and transferable representations. We further conduct a comparative study including Unsupervised Domain Adaptation, its conditional version for large label shifts, and the current standard analysis for the detection of the Crab Nebula under moonlight and normal conditions with the LST-1. Each method is compared with the current data adaptation methodology. As a result, we find that data adaptation remains the most reliable approach under real observational conditions in the particular case of the LST-1.
\end{abstract}

\keywords{Gamma-ray astronomy(628) --- Convolutional neural networks(1938) --- Domain shift}


\section{Introduction} \label{sec:introduction}
Astronomy, in the light of gamma-ray messengers, has been gaining momentum over the last decades. In this context, several major ground-based Imaging Atmospheric Cherenkov Telescopes (IACT) have been constructed, notably the High Energy Stereoscopic System (H.E.S.S.) \citep{observatory_hess}, the Major Atmospheric Gamma-ray Imaging Cherenkov Telescope (MAGIC) \citep{observatory_magic}, and the Very Energetic Radiation Imaging Telescope Array System (VERITAS) \citep{observatory_veritas}. The Cherenkov Telescope Array Observatory (CTAO) aims to surpass the performance of the current generation of telescopes, enhancing the source detection sensitivity by a factor of five to ten, and to provide an energy coverage from $20$ GeV to $300$ TeV. Two arrays, being built on the North and South Hemispheres, will combine three types of telescopes — Large-Sized Telescopes (LSTs), Medium-Sized Telescopes (MSTs), and Small-Sized Telescopes (SSTs) — optimized for different energy ranges. Although the project is currently in its construction phase, the LST-1\footnote{https://lst.iac.es/}, the first telescope constructed on the CTAO North site, is operational and has successfully conducted gamma-ray source detections \citep{abe2021performance,lstlhaaso2023study}. 

\begin{figure}[h]
    \centering
    \includegraphics[width=\linewidth]{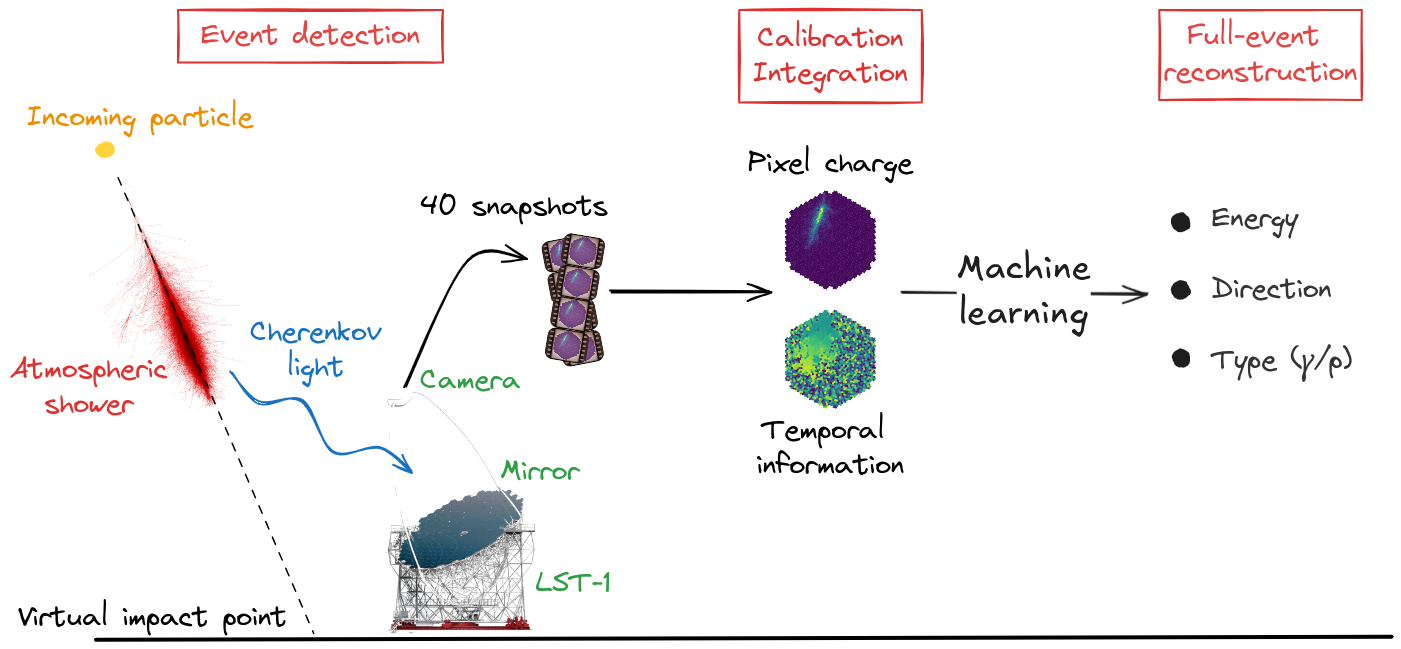}
    \caption{The detection workflow based on IACT with CTAO.}
    \label{fig:workflow}
\end{figure}

Gamma-ray source observation based on IACT is indirect, relying on the detection of Cherenkov light produced when gamma rays interact with the Earth’s atmosphere. This concept is illustrated in Figure \ref{fig:workflow}. When a high-energy primary particle, such as a gamma ray or a cosmic-ray hadron, enters the atmosphere and interacts with its particles, it initiates an Extended Air Shower (EAS). The resulting cascade contains a large number of secondary particles, some of which are sufficiently energetic to travel faster than the phase velocity of light in the atmosphere. Analogous to the sonic boom produced by a supersonic aircraft, this phenomenon results in the emission of Cherenkov radiation in the form of photons \citep{jelley1955iact}. The Cherenkov photons are then collected by an optical system made of photomultiplier tubes and directed onto a camera composed of $1855$ photomultiplier tubes (PMTs) arranged on a hexagonal grid. Each pixel covers about $0.1^\circ$, for a total field of view of about $4.3^\circ$. The PMT signals are sampled at $1$~GHz, which gives the nanosecond time resolution mentioned below. If the amount of light in a number of contiguous pixels surpasses the detection threshold, an acquisition is triggered and the event is stored as a sequence of images with nanosecond time resolution. The resulting images are further analysed to recover the physical properties of the incident particle. In this work, the properties of interest are the energy, direction of arrival, and particle type. The particle flux reaching Earth is predominantly dominated by hadron-initiated showers, which also initiate EAS. Thus, the sensitivity of IACT relies heavily on the ability to differentiate between gammas and hadrons.  It also depends on the angular resolution, which sets the size of the signal region.

Machine and deep learning techniques have been successfully applied to this task. In particular, the $\gamma$-PhysNet introduced in \citet{jacquemont2021thesis} is the first neural network for the study of gamma-ray sources for the CTAO. However, \citet{vuillaume2021analysis} reported that, while such methods can improve sensitivity at low energies, their performance strongly depends on the agreement between the training samples (simulations) and real data. These results highlight the need for developing new techniques with greater generalization power to enhance detection capabilities further. This study showed performance degradation in the presence of Night Sky Background (NSB), the residual light pollution engendered by moonlight, afterglow, stars in the field of view, and anthropogenic activities. It is classically compensated by adapting the training dataset using observational parameters. Yet, this procedure, referred to as data adaptation in the following, must be undertaken for each set of acquisitions due to the variability of the NSB. More general methods could have a role to play in overcoming this issue. A first step in this direction has been successfully achieved by coupling the $\gamma$-PhysNet with Unsupervised Domain Adaptation (UDA) techniques in \citet{dellaiera2023cbmi}, referred to as $\gamma$-PhysNet-DANN, to reduce biases introduced by NSB in a simulated context. It has been extended into the conditional $\gamma$-PhysNet-CDANN in \citet{DELLAIERA2026101176} to account for the inherent label shift within the training data. However, their applications to real observations, as experimented in \citet{dellaiera2024adass}, have attributed the best performance to data adaptation compared to the selected UDA approaches.

In general, UDA implements an auxiliary domain confusion task, intending to suppress domain shifts between real acquisitions and the simulated training sets. Nevertheless, its integration into the $\gamma$-PhysNet has illustrated conflicting gradients between the classification tasks, turning the model optimization into a difficult process \citep{DELLAIERA2026101176}. In this paper, we propose to position our methodology between data adaptation and UDA by incorporating observational parameters directly into the neural network through information fusion and Transformer pre-training. To this end, observational parameters are integrated into the model to improve robustness to variations in the observational conditions. Moreover, it requires no additional task. Therefore, the contributions of this paper are the following:
\begin{itemize}
    \item Relying on Conditional Batch Normalization (CBN) presented in \citet{devries2017modulating}, we present the $\gamma$-PhysNet-CBN, a novel approach for the full-event reconstruction of gamma-rays based on information fusion to increase robustness towards NSB.
    \item We introduce the $\gamma$-PhysNet-Prime, a Transformer model pre-trained using the Masked Auto-Encoding (MAE) strategy as described in \citet{he2021mae}.
    \item We compare the performance of the standard analysis, referred to as Hillas+RF, $\gamma$-PhysNet, $\gamma$-PhysNet-DANN, $\gamma$-PhysNet-CDANN, $\gamma$-PhysNet-CBN, and $\gamma$-PhysNet-Prime for the detection of the Crab Nebula from the LST-1.
\end{itemize}

This paper is organized as follows: we first display the current standard analysis of the CTAO and give a detailed description of the deep learning advancements that have been developed in Section \ref{sec:related_work}. We introduce our $\gamma$-PhysNet-CBN and $\gamma$-PhysNet-Prime approaches in Section \ref{sec:method}. Our models are tested on simulated data in the first place in Section \ref{sec:simulations}. Then, results on the detection of the Crab Nebula are given in Section \ref{sec:crab}. Finally, a discussion on the conclusion and the perspectives are engaged in Section \ref{sec:conclusion}.
In accordance with open science practices, the configuration files of all the trainings and analyses presented in this work, the weights of the trained models, and the resulting data products are archived and openly available \citep{michael_dell_aiera_2026_zenodo}.

\section{Related work} \label{sec:related_work}

\subsection{Machine learning approaches}
The conventional standard analysis for the CTAO is based on image and signal processing algorithms designed to extract relevant features from the images. Depending on the selected hypothesis, they are classified as moment-based or model-based. 

Relying on the Hillas algorithm proposed in \citet{hillas1985hillas}, the CTAO standard analysis is a moment-based algorithm that aims at extracting image parameters based on the distribution of pixel intensities up to their third moment. These parameters are then fed to Random Forests (RF) \citep{albert2008rf} or boosted decision trees \citep{ohm2009bdt}, or even Multi Layer Perceptron (MLP) \citep{murach2015neural} to predict the physical properties of the primary particles. When applied in coordination with RF, it is referred to as \textit{Hillas+RF}. Because Hillas+RF relies on an image cleaning procedure that removes most of the noise from the data \citep{1993ApJ...404..206R}, the full exploitation of low-intensity images is limited, leading to an additional loss of performance beyond that expected from fainter signals. This decline is primarily attributed to the increased difficulty in reconstructing faint images, where the Cherenkov signal is confined to only a few pixels. Template-based methods, such as Impact \citep{parsons2014impact} and Model++ \citep{denaurois2009modelpp}, employ likelihood functions to match the recorded signal with a bank of images. Although these techniques exhibit superior results compared to moment-based methods, especially at lower energies, the considerable computational time and resources they require will pose major challenges to be able to cope with the tremendous amount of data that CTAO will provide in the future. 

\subsection{Deep learning applied to IACT}\label{sec:iact_deep}
The application of deep learning for event reconstruction endeavours to address the issues encountered by classical machine learning approaches. It does not require preprocessing the inputs using cleaning procedures and utilizes the complete image information, holding the potential to enhance performance metrics, especially at low energies. A review of the existing methods has been established by \citet{demichev2024review}, and the next paragraph summarizes the state-of-the-art deep learning approaches as reported by the main IACT collaborations.

The H.E.S.S. experiment is located on the Namibian high plateaus, and consists of an array of five telescopes, including four 12-meter-diameter and one 28-meter-diameter instruments. In the works of \citet{shilon2019hess} and \citet{parsons2020hess}, the particle classification and the direction reconstruction of the primary events are performed by combining a Convolutional Neural Network (CNN) with a Recurrent Neural Network (RNN) in the same architecture, in a stereoscopic reconstruction procedure. This aims to account for the detection sequences with the time ordering dictated by the triggers of each of the telescopes. Further, \citet{parsons2020hess} has included the Hillas parameters as an auxiliary input of the neural network. Although authors shed light on an improvement for the particle classification, they measured similar results compared to Hillas+RF for the direction regression. In addition, they apply their model to real observations and conclude performance degradation due to the NSB in the region of the observed source. In the work of \citet{de2022hess}, three distinct tasks are handled using deep learning models: background rejection, multi-category classification for the specific particle class categorization, and shower anomaly detection to detect hypothetical beyond standard model signatures. They designed a CNN for the supervised task and an auto-encoder for the unsupervised one, under the assumption that the reconstruction error associated with an anomaly must increase compared to the mostly represented images in the training set. They concluded that their classifiers obtained state-of-the-art accuracy for background rejection and encouraging results in the case of the multi-category classification.

In the case of the MAGIC experiment, two 17-meter-diameter telescopes located at La Palma, authors from \citet{miener2021magic} implemented three single-task models to regress the energy, the direction of arrival, or the particle type separately. Furthermore, stereoscopy is introduced by concatenating the images into a unique multi-channel image. The domain confusion problem is partially tackled by cleaning the images before training the models, but this approach relies on the same image cleaning routines as the standard analysis. The authors obtained a similar sensitivity of detection regarding real acquisitions compared to the standard analysis.

As one of the first applications of deep learning to the CTAO, \citet{nieto2017exploring} explored the single-image classification framework and highlighted the feasibility of the approach. \citet{mangano2018cta} focuses on the full-event reconstruction problem (classification of the particle type and regression of the physical parameters) with multiple distinct models in a stereoscopic scenario, demonstrating great improvements in the reconstruction capabilities. \citet{nieto2021cta} define a monoscopic \textit{TRN-single-tel} model, embedding a shallow CNN with residual connections \citep{he2015resnet}. Although they achieve a full-event reconstruction, each task is addressed separately with a specific network, and multi-tasking has proved to be efficient in increasing performance when tasks are correlated \citep{kendall2018multitask, jacquemont2021cta}. Currently, most of the methods utilize time integrated pixel charges as input to their models. Yet, in contrast, most IACT cameras provide nanosecond time-resolved charge. Since the arrival time of Cherenkov photons from an EAS to the camera plane depends on the height of their radiation and the distance to the telescope, these waveforms contain additional information that could be valuable for event classification. Studies by \citet{spencer2021cta} and \citet{miener2025iactwaveformanalysisbased} investigate the potential of leveraging this waveform information using deep learning methods to suppress the air shower background caused by both protons and electrons. Although effective background rejection of electrons is challenging, incorporating this information appears to improve gamma/hadron separation performance. \citet{riquelme2023semi} explores semi-supervised learning associated with observation-like simulations with a pseudo-labelling strategy consisting of assigning the classifier's prediction as the true label of the unlabelled data. As the classifier cannot correctly classify in the early stages of the training, an epoch-dependent weighted loss allows shifting from a training dominated by labelled data to the exclusive use of unlabelled data. The feature representation is extracted using a CNN encoder, and it illustrates the correlation between the Hillas parameters and the latent features. Remarkably, authors of \citet{jacquemont2021cta} introduce the $\gamma$-PhysNet, the first full-event reconstruction neural network of the CTAO. Oppositely to the Hillas+RF mono-task standard analysis, the neural network reconstructs each parameter simultaneously. It has been successfully applied in inference on both simulated and real data in \citet{vuillaume2021analysis}. The most remarkable result on simulations concerns the performance of the neural network model at low energies, where it outperforms the Hillas+RF on all metrics. In addition, the performance of the model has been evaluated on real sources, and it is noticeable that the $\gamma$-PhysNet detects, on average, more gamma events for a given level of  residual cosmic-ray background. Yet, this study also highlights the impact of the NSB on the model results, and concludes on the necessity to implement complementary strategies to retrieve the loss of performance. More recently, FreePACT, introduced in \citet{schwefer2024freepact}, is a hybrid reconstruction method that combines maximum-likelihood fitting with machine learning. Rather than directly predicting the physical properties of the incident gamma ray, FreePACT uses a neural network to approximate the probability density of the measured charge in each camera pixel, conditioned on the shower parameters and pixel position. Authors report improvements in angular and energy resolution compared with conventional likelihood-based approaches as well as faster inference time.

\subsection{Unsupervised Domain Adaptation}
UDA aims to improve the generalization of a model trained on a labeled source domain to a target domain for which labeled data are unavailable. It has been applied to IACT in the previous work of \citet{dellaiera2023cbmi} to tackle the covariate shift engendered by the NSB. Authors implemented the $\gamma$-PhysNet-DANN, an extension of $\gamma$-PhysNet with the Domain Adversarial Neural Network (DANN) \citep{ganin2016domainadversarial}. DANN is an adversarial discriminative model that associates a domain discriminator $D$ to the model, along with a dual min-max objective function to learn domain-invariant features. The adversarial optimization between the backbone $G$ and the classifier $D$ can be formulated using a Gradient Reversal Layer (GRL) $\mathcal{R}$. This pseudo-function simply reverses the sign of the domain classifier gradients during the backward pass. In addition to reversing their sign, the gradients can also be weighted by an epoch-dependent function to ensure a smooth incorporation of the adaptation process over time. The likelihood associated with DANN can be defined, using the Cross-Entropy (CE) metric, as:

\begin{equation}
    \mathcal{L}_{DANN} = \sum_{i} CE\left(D(\mathcal{R}\left[G(x_i)\right]), d_i\right)
\end{equation}

The $\gamma$-PhysNet-DANN allows for recovery from the loss in performance introduced by biased data, converging towards the optimal performance. However, the label shift problem is not considered in this previous work, although it is known to be a source of performance deterioration in domain adaptation \citet{liu2021adversarial}.

Following the work of \citet{liu2021adversarial} on importance weighting, \citet{DELLAIERA2026101176} introduce the conditional version of DANN (CDANN) to tackle the extreme label shift encountered with the LST-1 dataset. As the ratio of gammas and protons can be estimated from previous observations, it is possible to evaluate the value of the class-wise (gamma and proton) balancing parameter $\omega \in \mathbb{R}^2$, leading to $\omega_{p} > 0$ and $\omega_{\gamma} \approx 0$, which is equivalent to minimize the discrepancy between the simulated protons and the whole target dataset. We denote $\mathcal{D}_S = \{p_S^{(i)}, \gamma_S^{(j)}\}_{i,j}$ the source data containing the source protons $\{p_S^{(i)}\}_i$ and the source gammas $\{\gamma_S^{(j)}\}_j$, and $\mathcal{D}_T = \{p_T^{(i)}, \gamma_T^{(j)}\}_{i,j} = \{x_T^{(k)}\}_k$ (as they are undifferentiated by nature in the training target dataset) the target data containing the target particles $\{x_T^{(k)}\}_k$, in which protons and gammas cannot be distinguished. Specifically, for DANN, the domain classifier loss is masked based on the source label class, and the loss function becomes:

\begin{equation}
    \mathcal{L}_{DANN} = \sum_{i | x_i \in \{p_S, x_T\}} CE\left(D(\mathcal{R}\left[G(x_i)\right]), d_i\right)
\end{equation}

\subsection{Information fusion as a mechanism to inject additional knowledge to the network}

Information fusion refers to the process of combining complementary information from different sources within a model to obtain a more informative representation. In a neural network, this can involve combining the features extracted from an input image with additional contextual information, such as acquisition conditions, sensor characteristics, or environmental parameters. 

A major drawback of the application of current methods is the lack of generalization capability, making them sensitive to distribution discrepancies, in particular between the simulations used for training and the real telescope acquisitions. This domain shift can nevertheless be reduced by taking into account measures of NSB during data acquisitions. The work of \citet{parsons2022investigations} has demonstrated that the NSB is one of the most contributing factors of domain discrepancy. A standard correction consists of modifying the training synthetic data through the addition of the measured needed Poisson noise to match the real background. This noise padding procedure is hereby named data adaptation. Ideally, the noise should be added at the waveform level, before the pulse integration, but it is a costly process. A simpler method consists of adding the noise directly at the integrated pixel charge level. Although NSB tuning leads to an increase in performance \citep{jacquemont2021cta}, other unknown differences persist and limit the possible gains, especially at lower energy levels. Yet, detecting gamma-rays at this low energy range is crucial as they carry the majority of the gamma flux, particularly for extragalactic sources. Neglecting this portion of the electromagnetic spectrum ultimately decreases the detection capabilities, limiting the quantity of data available for the analysis. In such scenarios, the integration of external observational parameters in the training process can enhance the visibility of additional but critical information to the model. This learning approach, referred to as multi-modal, aims to leverage complementary information from different aspects to improve the performance of machine learning models, making them understand and interpret data more humanlike (\citet{pineau2014fusion}).

Additional parameters can be incorporated into a network in several ways. The classical approach is information fusion, in which supplementary inputs are aggregated at different stages of the network. Depending on where the features are combined, it is referred to as early, intermediate, or late fusion \citep{pineau2014fusion}. Beyond these schemes, more sophisticated mechanisms have been developed in the literature. Attention mechanisms \citep{vaswani2017attention}, for example, enable a network to focus on the most relevant parts of the input by dynamically weighting the importance of different features, which improves performance on complex tasks and makes them naturally suited to information fusion. In Transformer architectures, external variables can be projected by a trainable MLP into tokens that are then integrated with the image token representation and weighed against the other projected patches within the attention mechanism. Alternatively, the additional variables can serve as a conditioning signal through CBN modules, as introduced by \citet{devries2017modulating}. Here, normalization layers are extended to learn not only scaling parameters but also input-dependent shifts, with the conditioning implemented as a simple MLP projection. For variations such as NSB, conditioning the model through normalization shifts is physically motivated, due to the nature of the Poisson noise within the observations.

\section{Method} \label{sec:method}

\subsection{Motivation}
In the case of IACT, known discrepancies between real and simulated data are dominated by NSB variations \citep{parsons2022investigations}. Simulations intrinsically contain a noise approximated by a Poisson distribution of mean $\lambda_{MC}$ that aims to reproduce the real background of the telescope images. It describes the NSB contribution to the integrated charge of a pixel, expressed in photo-electrons (p.e.). In simulations, $\lambda_{MC}$ is usually kept constant across the whole dataset. However, during real data acquisitions, external factors like moonlight, starlight, afterglow, and zodiacal light, among others, cause the amount of light pollution to fluctuate over time. In this case, the noise can still be approximated by a Poisson distribution, but with a time-dependent mean, $\lambda_{real} = \lambda_{real}(t)$. A solution previously defined as data adaptation, consists of modifying the simulated images so that their background matches the observed NSB level by injecting additional Poisson noise with parameter $\overline{\delta\lambda} = \overline{\lambda_{real}(t)} - \lambda_{MC}$, where $\overline{\lambda_{real}(t)}$ is the average NSB level measured during a consecutive observation sequence of $20$ to $30$ minutes called run \citep{denaurois2021catalogues}. This strategy ultimately yields an increase in performance, as illustrated in \citet{vuillaume2021analysis} but can be a very costly process as it potentially requires training a separate model for each run. Moreover, temporal binning at the run level may lack the necessary resolution to capture significant intra-run variations in NSB, leading to suboptimal outcomes. This highlights the requirement for more granular or robust analytical frameworks.

\subsection{Information fusion with CBN modules}

\subsubsection{Batch Normalization}
Historically, normalization has been introduced in the pre-GPUs era as a trick to stabilize and accelerate the speed of convergence of former models \citep{lecun1998gradient}. Nowadays, the most widely used feature normalization approach is Batch Normalization (BN) \citep{ioffe2015batchnorm}, aiming at maintaining stable gradients for the optimization of the model's parameters. Therefore, it increases the speed of reaching the training regime and diminishes the influence of parameter initialization, allowing the use of greater learning rates. If the input and the output tensors of the BN algorithm are respectively denoted as $F_{i,c,x,y}$ and $O_{i,c,x,y}$, where $i,c,x,y$ define the indices of the batch ($i \in \{1,..., N\}$), the channel\footnote{in the LST-1 case, there are two channels: pixel charges and temporal information as described in Fig. \ref{fig:workflow}} ($c \in \{1,..., C\}$), and the pixel coordinates ($x,y \in \{1,..., X\} \times \{1,..., Y\}$), the normalization procedure is described in \citet{bjorck2018understanding} as:

\begin{equation}
    O_{i,c,x,y} = \gamma_c \frac{F_{i,c,x,y} - \mu_c}{\sqrt{\sigma_c^2 + \epsilon}} + \beta_c, \forall i,c,x,y
\end{equation}

where $\gamma_c$ and $\beta_c$ are the training parameters, and $\epsilon$ is small constant to prevent division by $0$. Defining $K=(N \times X \times Y)^{-1}$, the mean $\mu_c = K \sum_{i,x,y} F_{i,c,x,y}$ and variance $\sigma_c^2 = K \sum_{i,x,y} (F_{i,c,x,y} - \mu_c)^2$ are computed per channel components to standardize the feature distribution $F_{i,c,x,y}$ in the $c$-axis. Because of possible numerical instability, $\epsilon$ is used in the denominator term. The trainable parameters offer the flexibility to cancel the effect of the BN if necessary by optimizing the BN weights so that $\gamma_c = \sqrt{\sigma_c^2 + \epsilon}$ and $\beta_c = \mu_c$.

\subsubsection{Conditional Batch Normalization}
\begin{figure}[h]
    \centering
    \includegraphics[width=\textwidth]{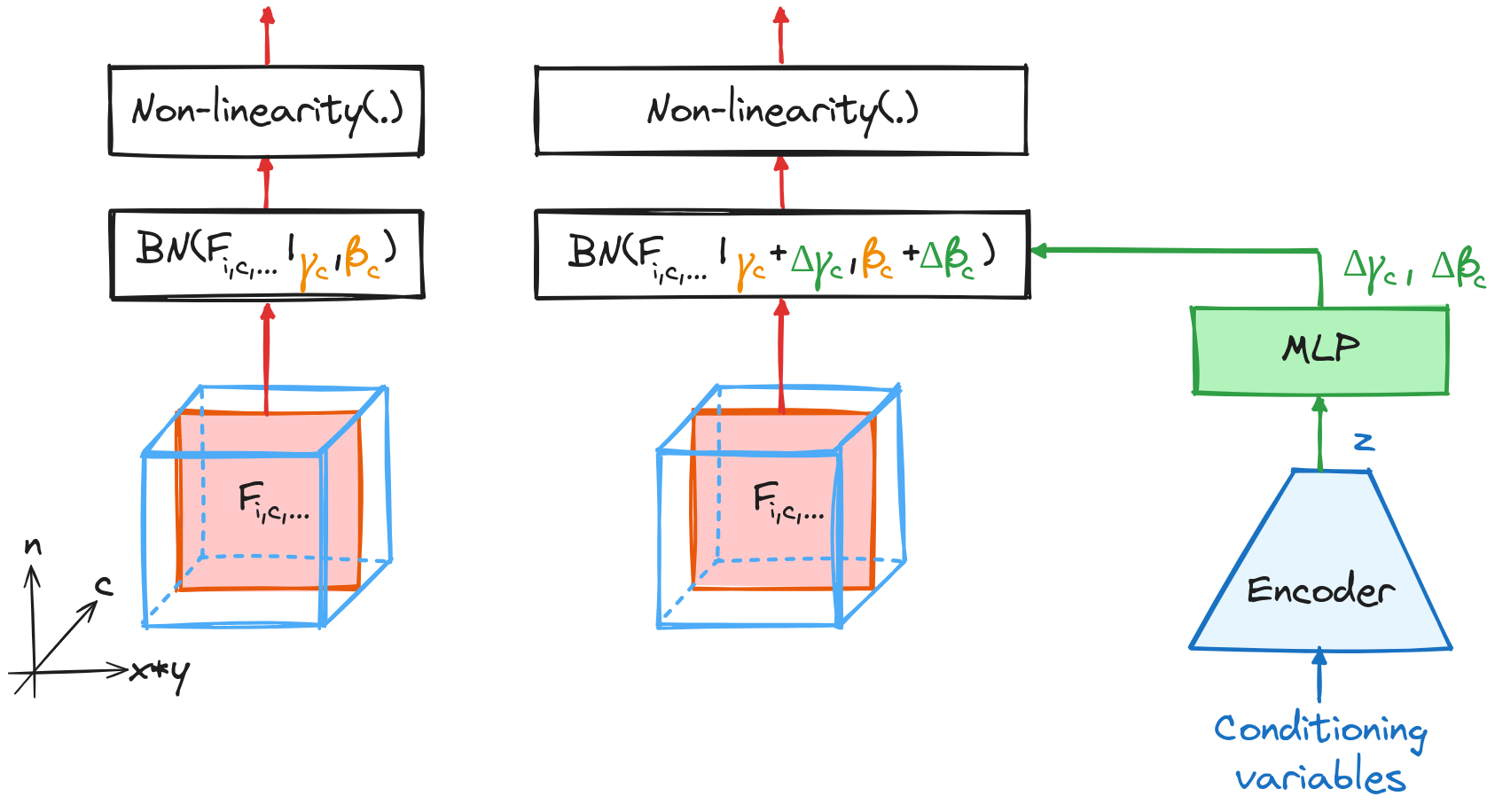}
    \caption{The BN mechanism (left) and the CBN mechanism (right). Illustration inspired from \citet{devries2017modulating}.}
    \label{fig:illustration_cbn}
\end{figure}

Originally introduced as a strategy to modulate pre-trained ResNet models, CBN aims at replacing BN layers to allow fine-tuning networks with the possibility of adding extra conditioning variables. Furthermore, the strategy can also be applied in an end-to-end context. Classically, it offers the flexibility of computing extra parameters as $\Delta \gamma_c$ and $\Delta \beta_c$, and to add them to the traditional scaling and shifting parameters $\gamma_c$ and $\beta_c$ from the BN modules, as illustrated in Figure \ref{fig:illustration_cbn}. The shifts are obtained using the projection of conditioning variables with an additional encoder into a common latent feature space, denoted as $z$. Each CBN module, indexed by the integer $k$, has its own parameters that compute the shifts. In summary, $\Delta \gamma_{c}^{k} = f_{\gamma}^{k}(z)$ and $\Delta \beta_{c}^{k} =  f_{\beta}^{k}(z)$, where the functions $f_{\gamma}^{k}$ and $f_{\beta}^{k}$ are MLP that computes the shifts of the $k^{th}$ CBN module from the conditioning latent space $z$. In the following, we omit the index $k$ for simplicity. Overall, the general formulation can easily be extended from the BN equation.

\begin{equation}
    O_{i,c,x,y} = (\gamma_c + \Delta \gamma_c) \frac{F_{i,c,x,y} - \mu_c}{\sqrt{\sigma_c^2 + \epsilon}} + (\beta_c + \Delta \beta_c), \forall i,c,x,y
\end{equation}

We refer to the $\gamma$-PhysNet-CBN when CBN modules are integrated into the $\gamma$-PhysNet.

\subsubsection{Scalar conditioning variables}
We introduced CBN modules to increase the model's robustness to NSB variations. In the simplest setup, the simulated background added in the synthetic dataset follows a Poisson distribution of mean $\lambda_{MC}$, identical for all pixels. In these conditions, the utilization of CBN modules provides limited benefit since the shift is constant, and the model can be trained on the noisy simulations directly. Then, taking into account the fact that NSB naturally fluctuates during runs, we propose a more realistic perturbation by allowing the Poisson mean to vary from one image to another. Here we consider the case where the additional NSB level is sampled,
independently for each image, from a uniform distribution, $\delta\lambda \sim \mathcal{U}(0,1)$~p.e. The corresponding Poisson noise of mean $\delta\lambda$ is added independently to the integrated charge of each pixel, on top of the
intrinsic noise of the simulations, so that the total background follows a Poisson distribution of mean $\lambda = \lambda_{\mathrm{MC}} + \delta\lambda \in [1.77, 2.77]$~p.e. The sampled value $\delta\lambda$, i.e., the NSB excess with respect to the simulations, is used as the conditioning input. This scenario typically corresponds to data augmentation, exposing the model to a range of noise conditions.

Yet, the NSB is not the only contributing factor of discrepancies, and the pointing direction can play a significant role, as described in \citet{vuillaume2021analysis}. In fact, any scalar feature could be used as input as long as they can be simulated. Thus, the addition of the zenith and azimuth angles is a promising extension to ensure robustness of the model against observation pointing variations. It translates by utilizing synthetic images from different simulated pointings, and injecting their corresponding angles as conditioning inputs. This extension can be considered as a short-term objective of this work.

\begin{figure}[h]
    \centering
    \includegraphics[width=\textwidth]{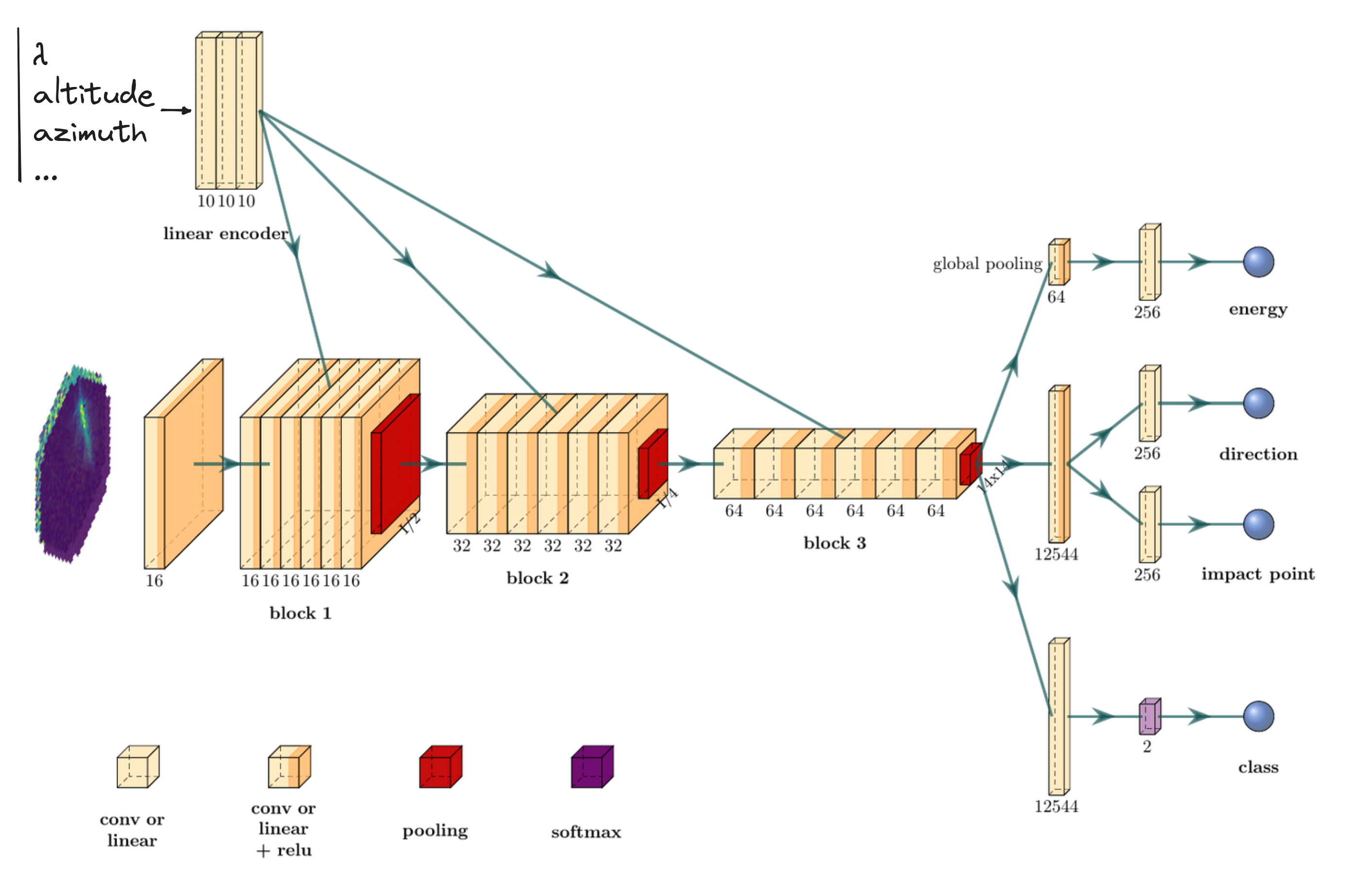}
    \caption{The $\gamma$-PhysNet-CBN architecture with scalar conditioning.}
    \label{fig:architecture_cbn}
\end{figure}

Then, input conditioning, in the form of multiple scalars, can be easily integrated by concatenating them into an input vector. In that case, a linear encoder, in the configuration of an MLP, has enough capacity to create an intermediate projection of the variables. An illustration of the $\gamma$-PhysNet-CBN with scalar input conditioning is given in Figure \ref{fig:architecture_cbn}. In this work, only the parameter $\lambda$ describing the NSB is considered as conditioning input.

\subsection{The \texorpdfstring{$\gamma$}{gamma}-PhysNet-Prime for reducing data discrepancy}

UDA and CBN rely on the idea that discrepancies are tackled during the physical parameter learning process. However, if the model can learn a data representation that is both general and relevant - through some pre-training strategy, for instance - its parameters may already be aligned in a way that limits domain shift. Building on this principle, the MAE approach, presented in \citet{he2021mae}, introduces a methodology in which $75\%$ of the input tokens are randomly masked, and the model is trained to reconstruct the missing parts as an inpainting problem. The strength of MAE lies in its ability to learn to fill in these gaps, which promotes robust generalization to unseen data. By focusing on reconstructing incomplete inputs, the model learns feature representations that are not overfit to the training data but instead capture broader patterns and structural elements in both signal and background.

\begin{figure}[h]
    \centering
    \includegraphics[width=\linewidth]{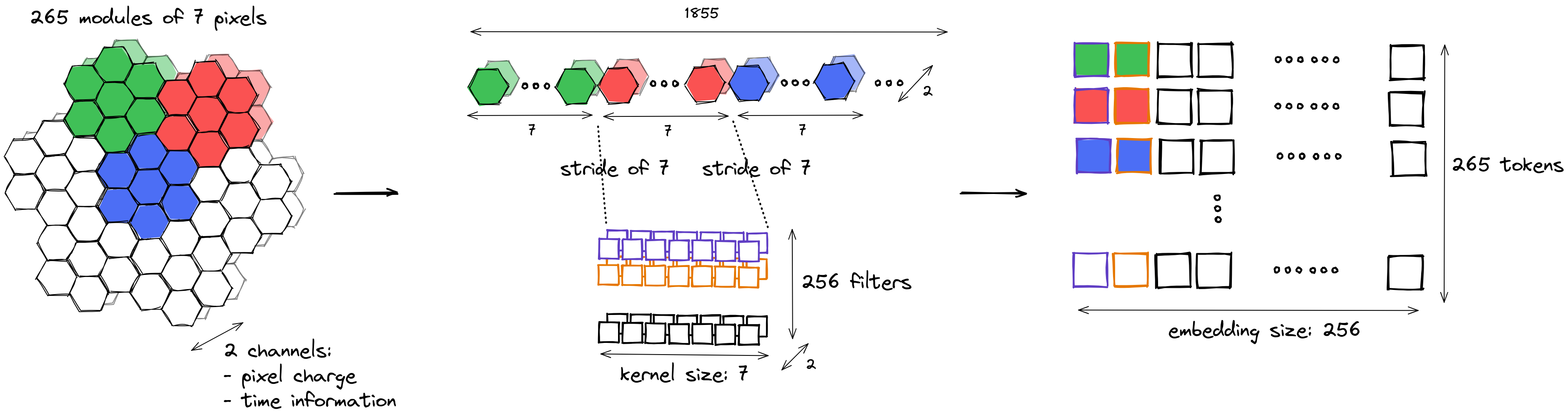}
    \caption{Tokenization of the hexagonal LST-1 images.}
    \label{fig:tokenization}
\end{figure}

In the foundational work on Vision Transformers (ViTs) \citet{dosovitskiy2021vit}, input images $I \in \mathbb{R}^{224 \times 224 \times 3}$ are divided into patches of size $P \in \mathbb{R}^{16 \times 16 \times 3}$, resulting in $196$ non-overlapping patches. However, in applications involving LST simulations and observational data, images are naturally arranged on a hexagonal grid. Applying Transformer models directly to such data requires resampling onto a regular grid, typically with bilinear interpolation. Although it facilitates efficient training for CNN-based models, without performance loss, leveraging the original hexagonal grid structure becomes particularly appealing for Transformer models. This layout mirrors the underlying electronics of the photomultiplier tube system, where groups of $7$ pixels are hardwired into $265$ discrete modules that together form the $1855$-pixel camera. Capitalizing on this hardware design, we propose a patchification strategy that groups pixels according to their physical modules, as illustrated in Figure \ref{fig:tokenization}. Since pixels within a module are stored contiguously in memory, both patchification and embedding can be efficiently realized using a convolutional layer with a stride of $7$.

After completing pre-training with the MAE methodology, the model is fine-tuned for the downstream task of reconstructing the incident particle physical parameters. During this phase, only the encoder is retained to transform input images into a meaningful latent representation, and the decoder is discarded. In line with standard Transformer practices, task-specific tokens are introduced by concatenating them with the sequence of embedded image patches. These tokens, initialized as trainable parameters, are responsible for capturing information relevant to specific prediction tasks. These task-specific latent vectors are each directed to one of four output branches—simple multilayer perceptrons, each dedicated to reconstructing a particular physical parameter.

\section{Application of the \texorpdfstring{$\gamma$}{gamma}-PhysNet-CBN and \texorpdfstring{$\gamma$}{gamma}-PhysNet-Prime to simulations} \label{sec:simulations}
In this section, we use the LST project dataset (Prod5 LST-1 mono-trigger) created with CORSIKA \citep{heck1998corsika} and \texttt{sim\_telarray} \citep{bernlohr2008simtelarray} at a zenith angle of $20^{\circ}$ and an azimuth of $180^{\circ}$. These simulations are pre-processed using \lstchain~v0.9.1 \citep{lopez2022lstchain, ctapipe-icrc-2023}, following the pixel-wise charge integration method described in \cite{abe2023crab}. It corresponds to simulated gamma-ray and proton events as detected by the LST-1. For each event, the data includes two inputs per pixel: the total charge amplitude and the mean photon arrival time. These dual-input data points serve as input for our considered models.

In the case of CNN-based architectures and since the sensor data is structured on a hexagonal grid, we employ the dl1-data-handler library \citep{kim2022dl1dh} to interpolate the data onto a regular grid using bilinear interpolation without sacrificing performance \citep{nieto2021cta}.

Consistent with previous research on event reconstruction for CTAO \citep{dellaiera2023cbmi, jacquemont2021cta}, we split the training data into $80\%$ for training and $20\%$ for validation. The training dataset consists of $1.1$M gamma events with diffuse origins and $0.76$M proton events. In the test set, we use $1.1$M gamma events simulating a point-source, along with $0.76$M proton events.

\subsection{Figures of merit}
We evaluate the models on the test simulations with four metrics, computed in bins of true energy: the Area Under the ROC Curve (AUC), the angular resolution, the energy resolution and the energy bias. The angular resolution and the energy resolution and bias are derived from two of the Instrument Response Functions (IRFs), the point spread function and the energy dispersion. The AUC characterises the gamma/hadron separation. These metrics are computed from LST-1 mono-trigger simulations with the event selection described below, following \citet{abe2023crab}, and serve to compare the methods with each other.

\paragraph{Gamma classification}
The gammaness refers to the classification score attributed to the incident particle and corresponds to how likely it is expected to be a gamma event. The Receiver Operating Characteristic (ROC) curve gives the fraction of gammas correctly classified as a function of the fraction of protons wrongly classified as gammas, when the cut on the gammaness changes. The AUC equals $1$ for a perfect classifier and $0.5$ for a random one. It is here computed per true gamma energy bin (vs all proton events) to assess the classification power.

\paragraph{Angular resolution}
The angular resolution ($\theta_{\sigma})$ represents the angle within which 68\% of the reconstructed gamma-rays are contained relative to their true direction. It is computed using 70\% of the gamma events with the highest gammaness.

\paragraph{Energy resolution and bias}
The energy resolution ($E_{\sigma}$) and bias ($E_{\mu}$) corresponds to the energy relative errors. They are respectively computed as one standard deviation and the median of the error between the reconstructed and true energy. 

\subsection{Training parameters}

\subsubsection{The \texorpdfstring{$\gamma$}{gamma}-PhysNet-CBN training hyperparametrization}
For each of the following experiments, the convergence of the $\gamma$-PhysNet-CBN is ensured within 150 epochs. Following the recommendation of \citet{jacquemont2021thesis}, the weights of the model are updated using the Adam optimizer with a learning rate of $1e^{-3}$, and the weights associated loss balancing function named Uncertainty Weighting (UW), proposed in \citet{kendall2018multitask}, are optimized with the Adam optimizer with a learning rate of $0.025$. Both optimizers have a weight decay of $1e^{-4}$. The batch size is $256$. A learning rate step scheduler is applied, and the rate is divided by $10$ every $25$ epochs. In total, the model contains $3.5$M parameters.

\subsubsection{The \texorpdfstring{$\gamma$}{gamma}-PhysNet-Prime training hyperparametrization}\label{sec:transformer_training}

\paragraph{MAE hyperparametrization}
The $\gamma$-PhysNet-Prime takes advantage of the peculiar hexagonal structure of the acquisitions, eliminating the need for interpolation. However, experimentation has proven essential to normalize pixel charge values prior to network input to address the wide dynamic range of the charges. The embedded representation is set to $256$, which is half of the size of Transformers of \cite{dosovitskiy2021vit}. The encoder comprises of $4$ Transformer blocks, the decoder $2$, with a total of $8$ attention heads. This configuration results in approximately 4.9 million parameters for our MAE model. Hyperparameters follow those of the original MAE implementation \cite{he2021mae}. Here, we use two learning rate schedulers: linear and cosine annealing — enabling a 40-epoch warm-up phase before gradual reduction. The AdamW optimizer is employed with a learning rate of $5 \times 10^{-5}$, a weight decay of $8 \times 10^{-3}$, and gradient moving average coefficients of 0.90 and 0.95. Model convergence is typically achieved within 1000 epochs. Given the computational needs, experiments were conducted with a single random seed. Finally, to extend the $\gamma$-PhysNet-Prime to the detection of the Crab Nebula, input reconstruction is performed on both simulated and real unlabeled datasets. The training and validation sets comprise $3.6$M and $0.4$M images respectively, obtained from a 90/10 split of a combined pool of 4.0M images. This pool gathers the 1.1M training simulations from Section \ref{sec:simulations} together with 2.9M real acquisitions sampled from Section \ref{sec:dataset}. Only a subset of the real acquisitions was retained, striking a balance between dataset representativeness and computational tractability.

\paragraph{Fine-tuning}
After completing the unsupervised MAE pre-training, the model can be further specialized for specific target tasks, and the weights optimized during MAE serve as the initialization point for subsequent fine-tuning. For particle reconstruction, these tasks correspond to incident energy, direction, impact point, and particle type. Since input reconstruction is no longer required at this stage, the decoder is removed, and four output branches are connected directly to the latent representation to predict the incident particle attributes. The resulting architecture contains approximately $3.2$M parameters. For this training phase, most hyperparameters are retained from $\gamma$-PhysNet. Notably, the UW task balancing algorithm is employed, and Adam optimizers are used for both the main network and log-variance parameters. The learning rate is set to $10^{-3}$ for the main model and $0.025$ for the log-variances, both with a weight decay of $10^{-4}$. Training proceeds for $500$ epochs, as further training tends to lead to overfitting, and a batch size of $256$ is used. The learning rate scheduling mirrors that of the MAE, except the warm-up phase is limited to the first five epochs.

\subsection{Results on simulated data}
In this section, we first evaluate the impact of NSB variations on the performance of the $\gamma$-PhysNet and then demonstrate the relevance of integrating CBN modules into the architecture of our baseline in order to increase robustness to these degraded scenarios.

\subsubsection{Impact of the NSB on the \texorpdfstring{$\gamma$}{gamma}-PhysNet}
Our goal is to assess the influence of the NSB on the $\gamma$-PhysNet. Training simulations intrinsically contain a fixed amount of noise, following a Poisson distribution of mean $\lambda_{MC}$. To simulate the perturbations, an additional Poisson noise of mean $\delta \lambda \in \{0.2, 0.4, 0.6, 0.8, 1.0\}\pe$ is added to the integrated charge of each pixel. Since the sum of two independent Poisson variables is a Poisson variable, the resulting noise follows a Poisson distribution of mean $\lambda = \lambda_{MC} + \delta \lambda$. We first train the $\gamma$-PhysNet using $\delta \lambda = 0\pe$, and test it on the specified range of noise levels. The best scenario corresponds to the case where the model is evaluated using $\delta \lambda = 0 \pe$, that is to say the optimal condition without domain shift.

\begin{figure}[h]
    \centering
    \includegraphics[width=\textwidth]{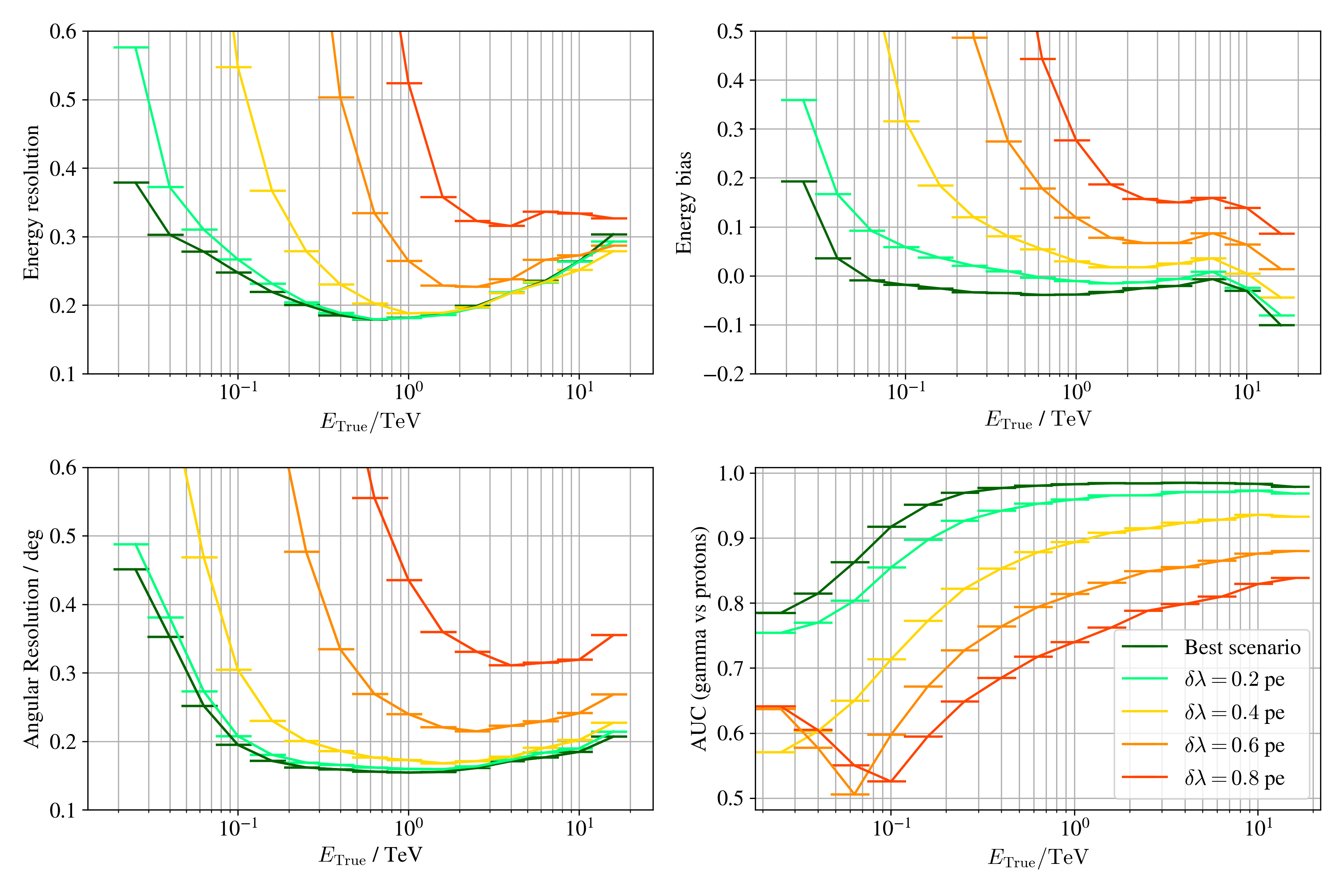}
    \caption{Impact of NSB on the baseline $\gamma$-PhysNet. The model is trained on a simulated dataset containing an intrinsic Poisson noise of mean $\lambda_{MC} = 1.77\pe$, and evaluated on test datasets with a Poisson noise of mean $\lambda = \lambda_{MC} + \delta \lambda$. Only one seed per experiment has been produced. The training parameters are identical to \cite{jacquemont2021thesis}.}
    \label{fig:irfs_gpn}
\end{figure}

The results are presented in Figure \ref{fig:irfs_gpn}. As expected, and in agreement with similar studies \citep{parsons2022investigations}, the $\gamma$-PhysNet is very sensitive to the difference in training and test distributions. The performance degrades dramatically as the energy decreases,where the pixels signal-to-noise ratio is less favourable.

\subsubsection{Impact of the NSB on the \texorpdfstring{$\gamma$}{gamma}-PhysNet-CBN}
\begin{figure}[h]
    \centering
    \includegraphics[width=\linewidth]{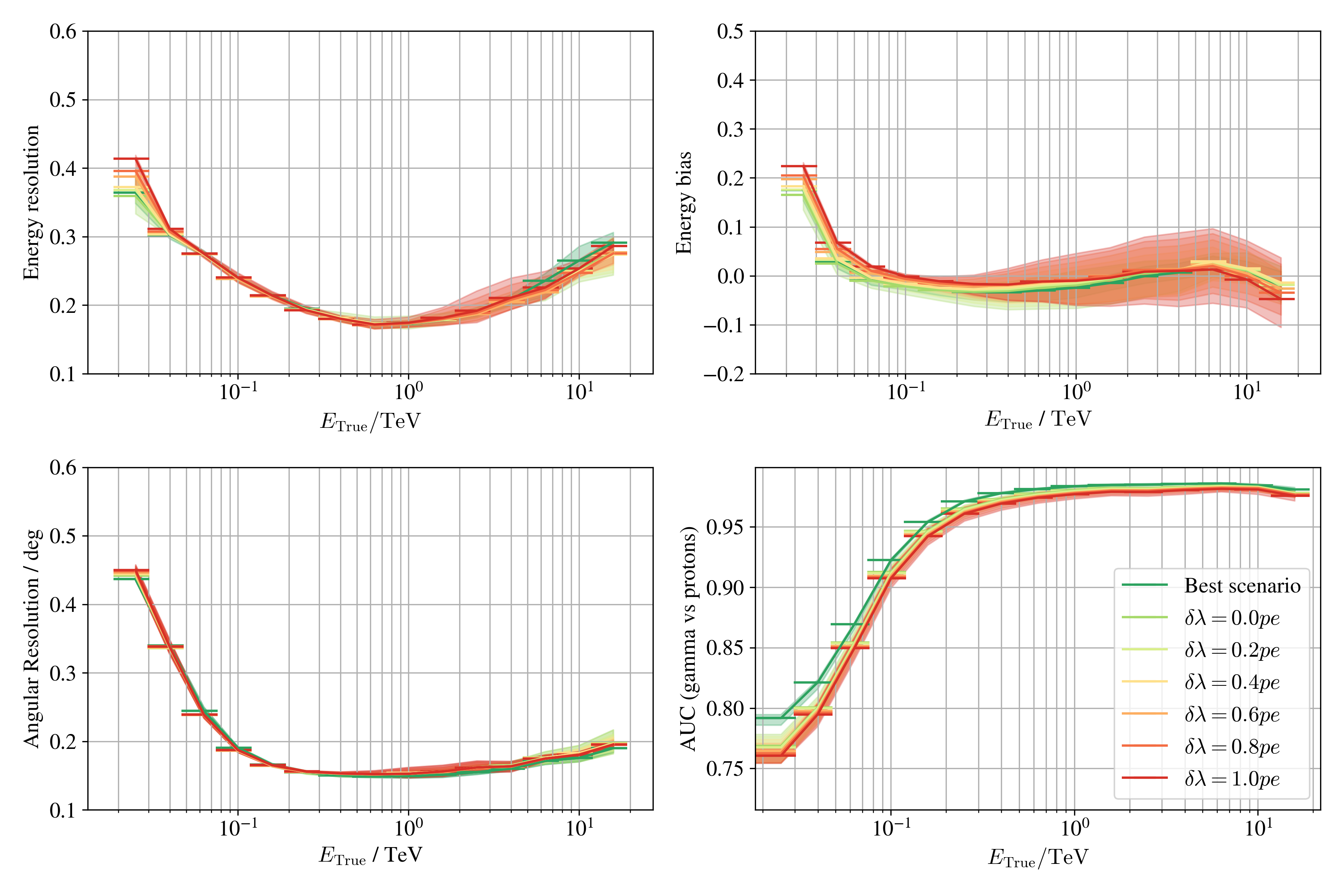}
    \caption{Impact of NSB on the $\gamma$-PhysNet-CBN. The model is trained on a simulated dataset containing an intrinsic Poisson noise of mean $\lambda_{MC} = 1.77\pe$, and evaluated on test datasets with a Poisson noise of mean $\lambda = \lambda_{MC} + \delta \lambda$. Five seeds per experiment have been produced, and the shaded area represents the seed uncertainty.}
    \label{fig:irfs_cbn}
\end{figure}

We now compare the performance of our novel approach under the same conditions. The benefits of integrating CBN modules into the $\gamma$-PhysNet to handle NSB variations are shown in Figure \ref{fig:irfs_cbn}. Remarkably, the resolution metrics reaches the best scenario's performances within the uncertainties and that regardless of the noise level applied to the data, indicating that the model successfully learned robust features from noisy images. The energy bias is slightly degraded between $1-10$ TeV, with greater variation at higher noise level, as measured by the surface area. Although a minor loss in classification power is observed at lower energies, the AUC remains almost aligned to the best case. In comparison to the previous methodology described in \citet{dellaiera2023cbmi}, the $\gamma$-PhysNet-CBN surpasses UDA in the specific and limited case of synthetic data considering only NSB variations. 

\subsubsection{Impact of the NSB on the \texorpdfstring{$\gamma$}{gamma}-PhysNet-Prime}
\begin{figure}[h]
    \centering
    \includegraphics[width=\linewidth]{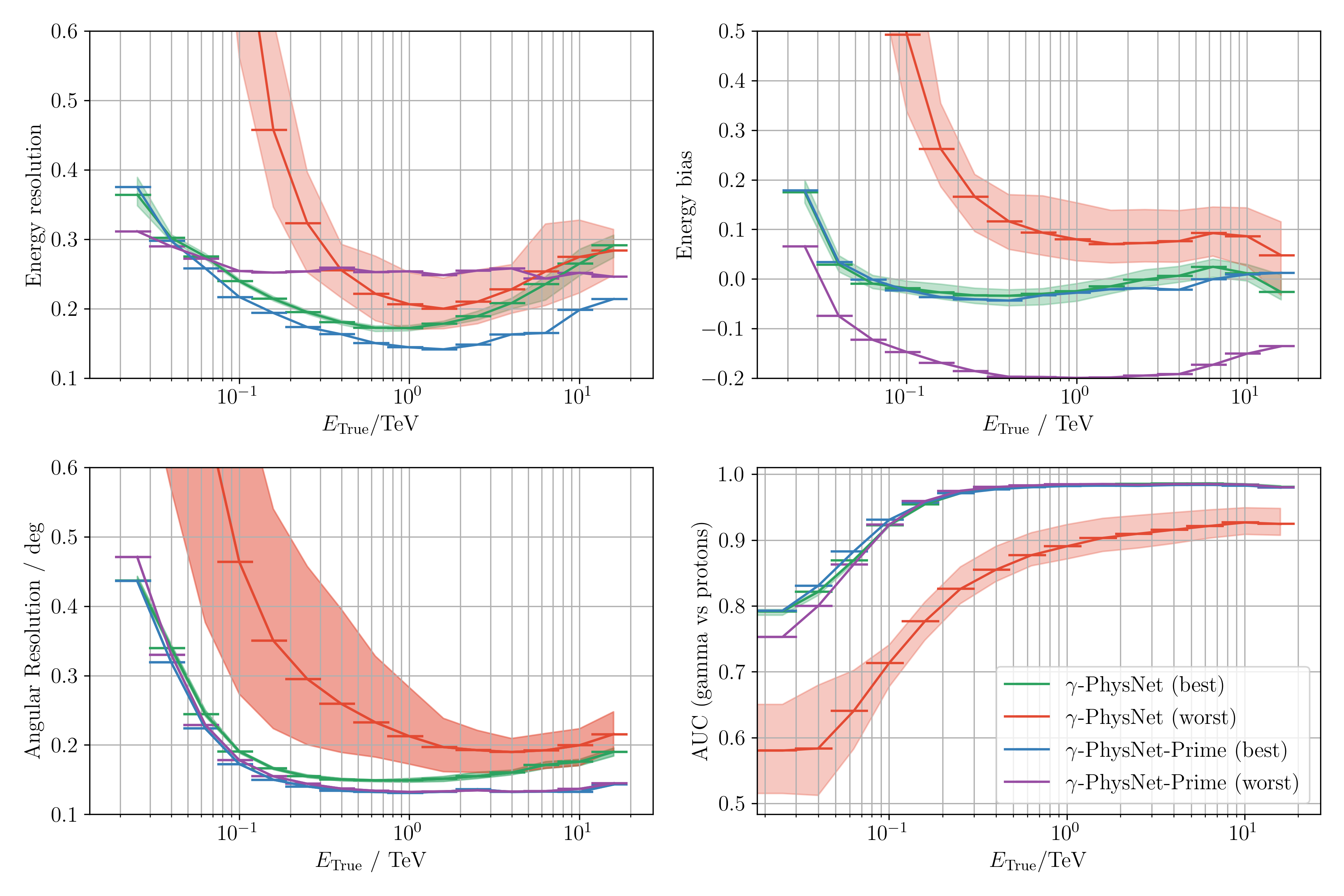}
    \caption{ Impact of NSB on the $\gamma$-PhysNet-Prime. The model is trained on a simulated dataset containing an intrinsic Poisson noise of mean $\lambda_{MC} = 1.77\pe$, and evaluated on test datasets with a Poisson noise of mean $\lambda = \lambda_{MC} + \delta \lambda$. Best and worst are here short for \textit{Best case scenario} and \textit{Worst case scenario} as previously explained.}
    \label{fig:irfs_transformer}
\end{figure}

In this section, the $\gamma$-PhysNet-Prime is evaluated on both perturbed and unperturbed simulation datasets while always being trained without an additional NSB component. In the best-case scenario, no NSB is added to the MC data, therefore corresponding to the NSB level seen at training. In the worst-case scenario, noise is introduced at a level $\delta \lambda = 0.46\pe$, which corresponds to the average MC-to-real data delta. Because of the very long training time (about 500 hours with one nvidia A100), only one seed has been produced, for which the results are illustrated in Figure~\ref{fig:irfs_transformer}.

In the worst-case scenario, a decline in performance is observed relative to the best-case results. Nevertheless, the model continues to demonstrate strong angular resolution and classification capabilities, with only a slight decrease at the lowest energy. However, it does exhibit a significant energy bias and a marked drop in energy resolution for energies above 0.1 TeV. This behaviour can be explained by the different impact of NSB fluctuations on the reconstructed quantities: additional NSB primarily modifies the overall image intensity, which is a key observable for energy estimation, while preserving the main geometrical properties of the shower images that drive directional reconstruction and particle classification. The $\gamma$-PhysNet-Prime therefore appears more sensitive to this global intensity shift for energy reconstruction than for the other tasks.

We also compare the $\gamma$-PhysNet-Prime to the baseline $\gamma$-PhysNet, to check that the pre-training does not degrade the nominal performance and to place the degraded case in context. This setup allows us to assess whether incorporating real images into the MAE's training data leads to improved model performance. A comparison of the two best-case models reveals that $\gamma$-PhysNet-Prime significantly outperforms the baseline in terms of energy resolution for energies above $5 \times 10^{-2}$ TeV. At the highest energy, the relative error is reduced by nearly 0.1 (corresponding to an improvement of approximately 33\%). The angular resolution is also substantially improved for energies exceeding 0.1 TeV, with enhancements reaching around 25\%. Comparable performances between data-adapted $\gamma$-PhysNet and $\gamma$-PhysNet-prime are observed on energy bias and AUC metrics. Despite the drawbacks mentioned above, the $\gamma$-PhysNet-Prime either falls within the error bars of the baseline or surpasses it under degraded conditions.

\section{Application and comparative study for the detection of the Crab Nebula} \label{sec:crab}
The Crab Nebula, a remnant of a supernova located in the Taurus constellation, approximately 6,500 light years from Earth, has been the first object to be detected by an IACT in 1989 \citep{1989ApJcrab}. Nowadays, given its brightness and stability in the energy of interest of IACT, it has been used extensively as a standard candle to benchmark IACTs hardware and software. The performances of the LST-1 regarding the detection of this source are presented in details in \citet{abe2023crab}.

We use LST-1 data of the Crab Nebula to compare the performances of the Hillas+RF method, the standard analysis, with deep learning algorithms presented previously: the baseline $\gamma$-PhysNet, introduced in subsection \ref{sec:iact_deep}, $\gamma$-PhysNet-CBN, the UDA models $\gamma$-PhysNet-DANN, $\gamma$-PhysNet-CDANN, and the $\gamma$-PhysNet-Prime.

\subsection{Analysis dataset}\label{sec:dataset}
\begin{figure}[h]
    \centering
    \includegraphics[width=\linewidth]{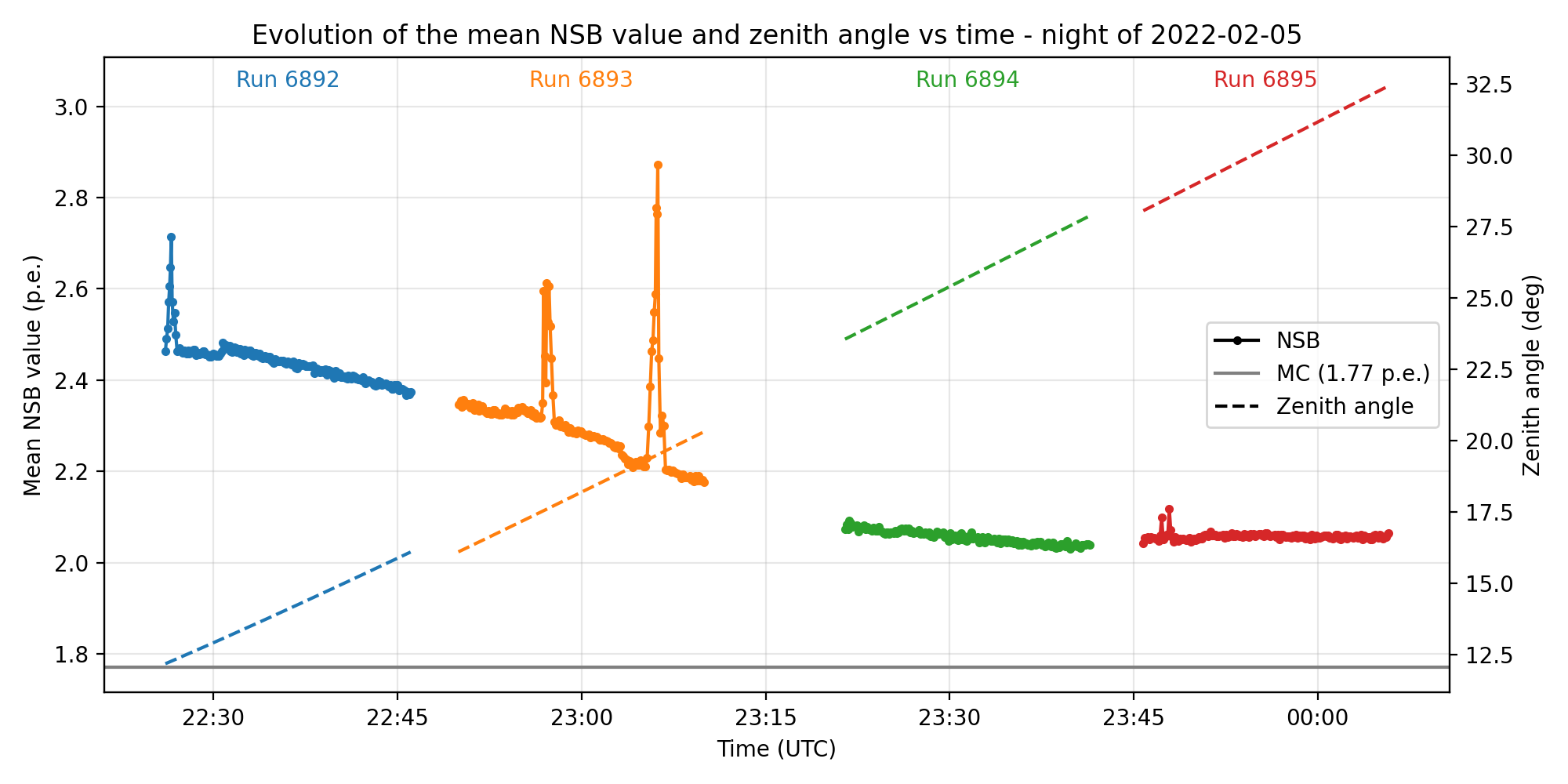}
    \caption{Evolution during the night of the NSB level described with $\lambda$ (solid lines, left axis), measured in the pedestal images, and of the zenith angle of the pointing (dashed lines, right axis), for each run. The grey horizontal line gives the intrinsic NSB level of the simulations, $\lambda_{MC} = 1.77\pe$.}
    \label{fig:evolution_nsb_zenith}
\end{figure}

In this analysis, the dataset we use includes four consecutive observation runs of the Crab Nebula performed by the LST-1 the night of the February 5th, 2022. The runs, of approximately 19 minutes each, are identified by the numbers $6892$, $6893$, $6894$, and $6895$, and are processed using the \lstchain~$v0.9.1$. Their properties are displayed in the table \ref{tab:dataset}. This dataset is a good study case due to the varied observational conditions it contains, enabling the evaluation of our techniques at different levels of complexity. The altitude of the Moon decreases during the night, until it passes below the horizon at the beginning of the third run. This defines two sub-datasets of two runs on which to perform the comparison of the algorithms: hereafter called respectively "moonlight" and "no moonlight" observation conditions.  Figure \ref{fig:evolution_nsb_zenith} shows, for each run, the evolution of the NSB level $\lambda$ and of the zenith angle. The runs $6892$ and $6893$, taken with the Moon above the horizon, have a higher NSB level than the runs $6894$ and $6895$. In all four runs, $\lambda$ is above the level of the simulations $\lambda_{MC}$.

\begin{table}[h]
    \centering
    \begin{tabular}{l|c|c|c|c}
          & $6892$ & $6893$ & $6894$ & $6895$ \\ 
        \hline
        Duration (s) & $1130$ & $1136$ & $1137$ & $1137$ \\
        Number of events (millions) & $9.5$ & $9.2$ & $8.6$ & $8.5$ \\
        Mean zenith angle (deg) & $14$ & $18$ & $26$ & $30$ \\
        Average intensity (pe) & $2.46$ & $2.35$ & $2.07$ & $2.07$ \\
        Moon altitude at run start (deg) & 11.75 & 6.70 & 0.06 & -5.04 \\
        \hline
    \end{tabular}
    \caption{Summary table of the properties of the dataset observation runs. The average \textit{intensity} is the average sum of the charges (in photoelectrons: pe) of the camera pixels of all the events of a given run.}
    \label{tab:dataset}
\end{table}

\subsection{Comparison benchmark}
For each of the samples of observation condition (moonlight and no moonlight), we compare the standard analysis (Hillas+RF) and the baseline ($\gamma$-PhysNet) with the UDA and CBN-based models by estimating figures of merit and performing sanity checks. A benchmark code, called \soft{gammascan} has been developed to carry out this analysis and is available on GitLab\footnote{\url{https://gitlab.in2p3.fr/gammalearn/gammana/crabdann}}.
It is built using the version 1.1 of \soft{gammapy}, the official high-level data analysis framework of CTAO (\citet{gammapy:2023, gpy_zenodo}).

\subsubsection{Figure of merit}\label{sec:figofmerit}

One estimator of the performance of the analysis chains is derived: the \textit{significance} $\sigma$. It quantifies how strongly the observed data deviate from the background-only hypothesis, expressed in units of Gaussian standard deviations. The level of background is computed with the reflected background technique: an offset is set between the telescope pointing and the source position. Then, a region, called \textit{ON} region, is selected around the source position. Reflected regions, called \textit{OFF} regions, are put around the telescope pointing position with the same offset and contain background events in the same proportion as in the \textit{ON} region, under an isotropic background hypothesis and radially symmetric telescope acceptance. Observations have been performed with an offset of 0.4 deg and the \textit{ON} region is set with a radius of $0.2$ degrees. Then the number of excess events $N_{e,ON}$ is given by:
\begin{equation}
    N_{e,ON}=N_{s,ON}-\alpha N_{b,OFF}
\end{equation}
where $N_{s,ON}$ is the total number of events in the \textit{ON} region and $N_{b,OFF}$ is the total number of events in the \textit{OFF} regions and $\alpha=\frac{1}{n_{OFF}}$ with $n_{OFF}$ the number of \textit{OFF} regions. In our study, we use the maximum number of \textit{OFF} regions provided by the \soft{gammapy} \soft{ReflectedRegionsFinder} for this offset and \textit{ON} region size, namely $n_{OFF}=4$.
The significance is estimated using the maximum likelihood estimation test that estimates whether the hypothesis $H_1$ that a source is detected ($N_{e,ON}\ne0$) is preferred over the null hypothesis $H_0$ for which there is only background ($N_{s,ON}=\alpha N_{b,OFF}$). The detailed calculation can be found in the work of \citet{lima1983sign}. This hypothesis testing is performed by applying the utility \soft{WStatCountsStatistic} of \soft{gammapy}.

\subsubsection{Sanity checks}

Figures of merit are used to estimate performances of algorithms but we also defined sanity check parameters: the \textit{minimal energy threshold}, the \textit{reconstructed position bias} and the angular resolution, which can be estimated with the \textit{angular and energy distributions} of both \textit{ON/OFF counts} and \textit{excess counts}. Owing to their uncertainties, these quantities do not allow the methods to be reliably ranked. They nevertheless provide a useful consistency check and can reveal whether a given method produces physically reasonable results.

\paragraph{Minimal energy threshold} We aim to estimate quantitatively how the methods behave at low energies with two different quantities. The first quantity uses the effective area, which is the ratio of reconstructed gamma-rays over the number of simulated ones, multiplied by the area inside which events have been simulated. Then, we choose as a minimal true energy threshold the true energy corresponding to 10\% of the maximal value of the effective area. This value must be computed from simulations and does not necessarily reflect the status of the real data. In order to tackle this issue, the second quantity yields a threshold obtained from real data: it uses the actual reconstructed excess events per energy bin. Here, the minimal reconstructed energy threshold is evaluated as the energy corresponding to 10\% of the maximal value of the excess counts histogram. The uncertainty of this quantity is assessed by generating 1000 histograms of \textit{ON} and \textit{OFF} counts per energy bin following a Poissonian law that are used to recompute the excess counts histogram. The Poissonian parameters are directly defined from the number of \textit{ON} and \textit{OFF} counts in each bin. The binning is deliberately chosen to be finer than the statistical uncertainty, so that the latter dominates over the granularity introduced by the binning. Accordingly, the binning is defined using 20 bins per decade on a logarithmic scale. 
The values obtained with these two approaches cannot be compared directly. The first characterizes the low-energy response of the effective area as a function of true energy, whereas the second is defined in reconstructed energy and depends on both the source spectrum and the instrument response. Nevertheless, each quantity can be compared across reconstruction methods as a consistency check. The aim is therefore not to require agreement between the two threshold estimates, but to verify that neither approach reveals a substantial shift in the low-energy performance of one reconstruction method relative to the other.

\paragraph{Reconstructed position bias} \cite{vuillaume2021analysis} highlighted a bias in the reconstructed position of the source with $\gamma$-PhysNet. In the present analysis, we evaluated this using the angular distance on the significance map between the source position and the center of the region with a radius of $0.25$ deg that yields the highest significance, over the detection threshold of 5$\sigma$. This is done using the \soft{gammapy} estimator \soft{find\_peaks}. The significance map is computed with the ring background method \citet{berge2007onoffbkg} that needs a background model estimated using the version v0.2.0 of the package \soft{BAccMod}\footnote{\url{https://github.com/mdebony/BAccMod}} \citep{baccmod_zenodo-v0.2}.

\paragraph{ON/OFF angular distribution} The technique used to compute the significance described in section \ref{sec:figofmerit} assumes an isotropic background within the field of view and a symmetric acceptance around the field of view. This can be verified by looking at the events distribution over regions of the same area with increasing offset from the center of the \textit{ON} and the \textit{OFF} regions. For better viewing, it is directly expressed in function of the offset squared. \textit{OFF} counts should be constant with increasing offset squared, while \textit{ON} events should be initially higher than \textit{OFF} counts, if there is a detected source, and then decrease to finally overlap with \textit{OFF} events. To verify the radial symmetry of the acceptance, we use for this check a dedicated set of three \textit{OFF} regions, numbered $1$, $2$, and $3$, placed at $90$, $180$, and $270$ degrees around the center of the field of view, measured from the direction of the \textit{ON} region. We verify that the spatial \textit{OFF} distribution is similar while using only the \textit{OFF} region $2$, the \textit{OFF} regions $1$ and $3$, or all three \textit{OFF} regions.

\paragraph{Excess angular distribution} The spreading of events around the point-like source is evaluated using an offset squared distribution as in the last paragraph, with the same three \textit{OFF} regions, but with the excess events. It is characterized by the radius $\theta_{68\%}$ of the region around the source position that contains 68.27\% of excess events. The uncertainty of this quantity is obtained by generating, following a Poissonian law, 1000 histograms of \textit{ON} and \textit{OFF} counts per bins of offset squared, that are used to recompute the corresponding excess counts histogram. In order to prevent an eventual \textit{ON/OFF} angular distribution asymmetry, a re-normalisation of the counts is made using the ratio of \textit{ON/OFF} events at a minimal radius of $0.32$ deg and a maximal radius of $0.4$ deg.

These sanity checks were successfully applied to all the results presented below and did not reveal any significant inconsistencies. We indeed checked that each of these quantities for all algorithms were statistically compatible with the Hillas+RF method.

\subsection{Analysis pipeline}\label{sec:pipeline}
For this analysis, we used both \textit{tuned} simulated data, by adding a Poissonian noise matching the one measured in the data, and \textit{untuned} simulated data to train the different algorithms and compare the effect of added noise.

To quantify the uncertainty inherent in the stochastic training process, each model, except the $\gamma$-PhysNet-Prime, is trained across multiple independent iterations governed by distinct random initialization states (seeds). This procedure simultaneously accounts for variability in data sampling, the sequence of mini-batches during optimization, and the random initialization of the neural network weights. By capturing these combined sources of aleatoric and procedural noise, the multi-seed approach provides an estimate of the model’s performance stability and confidence intervals in a realistic scenario. Due to experimental constraints and computation needs, there are 5 seeds for Hillas+RF with untuned training simulations, 4 seeds for Hillas+RF with tuned training simulations, 4 seeds for the CBN, 5 seeds for the $\gamma$-PhysNet and UDA models and only one seed for the $\gamma$-PhysNet-Prime. In the following figure \ref{fig:sign_plots}, the distribution of the seeds of a given experiment is shown as a violin plot, with the individual seeds overlaid.

We aim to perform a comparison of the algorithms across different energy ranges, with particular attention to the contribution of deep learning algorithms at low energies. However, selecting energy bin edges arbitrarily could lead to discrepancies in the number of events, since energy reconstruction depends on the algorithm. To ensure a fair comparison, we use intensity bins instead, as the intensity is a computed Hillas parameter attributed to each event. 
The lower edges of intensity bins are defined from the intensity values under which 95\% of the events reconstructed by the Hillas+RF method are excluded, considering events with gammaness greater than 0.3 and with reconstructed energies below 30 GeV and 2 TeV, respectively. This yields the values of 80 pe and 500 pe, respectively, and defines what we call in the following the \textit{low intensities}, \textit{high intensities} and \textit{all intensities} bins, as: $[80,500]\pe$, $[500,\infty[\pe$ and $[80,\infty[\pe$. The figures of merit and sanity checks described previously are performed on data samples produced with each of these intensity bins.

When reconstructing observation data, a cut on the gammaness is applied. This cut affects the signal-to-background ratio and the effective area and therefore must be optimized. Therefore, the dataset for each observation condition (two runs each) is split into two subsets using the event ID numbers across the two runs. This ensures that both subsets share similar observation conditions. The first one, containing odd event IDs, is used to optimize the cut yielding the highest signal significance. This optimized gammaness cut is then applied to the second subset, containing even event ids, on which the figures of merit and sanity checks are computed. 
The reverse configuration, with the cut optimized on the even event IDs and the figures of merit computed on the odd ones, was also performed; it yields consistent results and leaves the conclusions of this study unchanged, and these results are available in the appendix repository \citep{michael_dell_aiera_2026_zenodo}.

\subsection{Training parameters\label{sec:training_crab}}
We retrained the models proposed in \citet{dellaiera2023cbmi} using the following hyperparameters. Regarding the $\gamma$-PhysNet, they are identical to our CBN-based approach, but the convergence is ensured within $30$ epochs, and the learning rate scheduler divides the learning rate by a factor of $10$ every $10$ epochs. Concerning the UDA models, the domain classifier is composed of two fully-connected layers of $100$ features, combined with a ReLU activation function. The task balancing algorithm is Uncertainty Weighting. However, during our training phase, the inclusion of the domain confusion task into the task balancing strategy caused convergence issues, regardless of the conditioning or the training dataset. Therefore, for the real data analysis, the domain confusion loss function is weighted by a user-defined coefficient, which we set at $10^{-3}$, and the results presented below take into account this modification. Furthermore, the $\gamma$-PhysNet-DANN and its conditional version are optimized using $150$ epochs as well.

\subsection{The \texorpdfstring{$\gamma$}{gamma}-PhysNet-CBN inference workflow \label{sec:cbn_inference}}
During inference, $\gamma$-PhysNet-CBN uses pedestal images to estimate the NSB level $\lambda$ in the acquisitions. More specifically, data storage implementation requires that files—referred to as sub-runs—contain around 53k images, corresponding to a few seconds of observation. In our inference framework, each sub-run is processed in parallel. For each file, the images to be analyzed are loaded into memory together with the corresponding pedestal images acquired simultaneously. $\lambda$ is estimated from the pedestal images as the mean charge per pixel (p.e.), averaged over all pixels and all pedestal events of a given sub-run. This value is then used as a conditioning input for the entire sub-run. This approximation is sufficient, as a few seconds of observation do not produce significant variations in the NSB.

\subsection{The \texorpdfstring{$\gamma$}{gamma}-PhysNet-DANN target data sampling strategy}
UDA incorporates real data as the unlabelled target dataset. We aim at integrating the same number of labelled sources and unlabelled targets into the training set. However, in the case of this study, the labeled source training dataset is limited to $1.9$M images. Therefore, considering a balanced amount of source and target images, we need to carefully sample data from the available telescope observations to reach the same amount. Yet, real acquisitions contain observation variabilities that are either known (cf Figure \ref{fig:evolution_nsb_zenith}) or unknown. Therefore, we need to implement a target data sampling strategy to extract enough diversity in observation conditions for the training. There are a total of $36$M acquisitions in our Crab dataset, split into $4$ runs. Thus, the sampling strategy consists of loading $20$ sub-runs from each run. Regarding the training in moonlight condition, $20$ files from the run numbered $6892$ and $20$ from $6893$ are randomly selected, and all their events are considered. The same procedure is applied to the other scenario. Because a single sub-run contains roughly $53$k events, sampling leads to around $2$M images with $40$ files per training in total.

\subsection{Results on Crab observations}

\begin{figure}[h]
    \centering
    \begin{minipage}{\textwidth}
        \centering
        \includegraphics[width=1\linewidth]{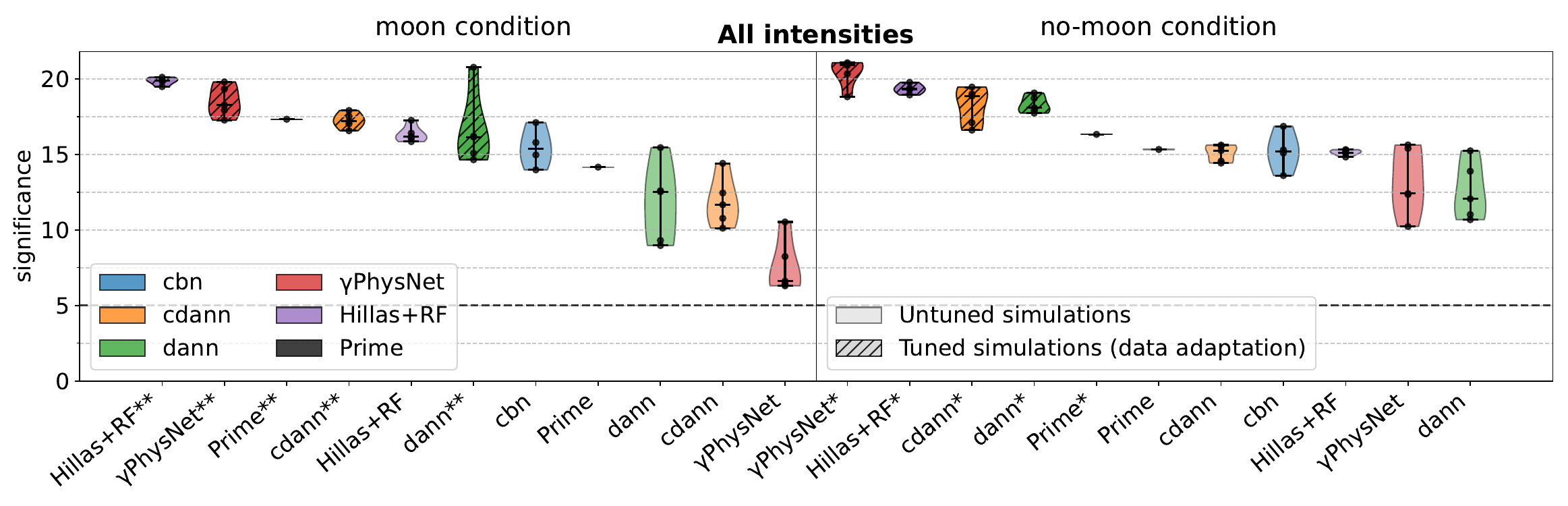}
    \end{minipage}
    \\
    \begin{minipage}{\textwidth}
        \centering
        \includegraphics[width=1\linewidth]{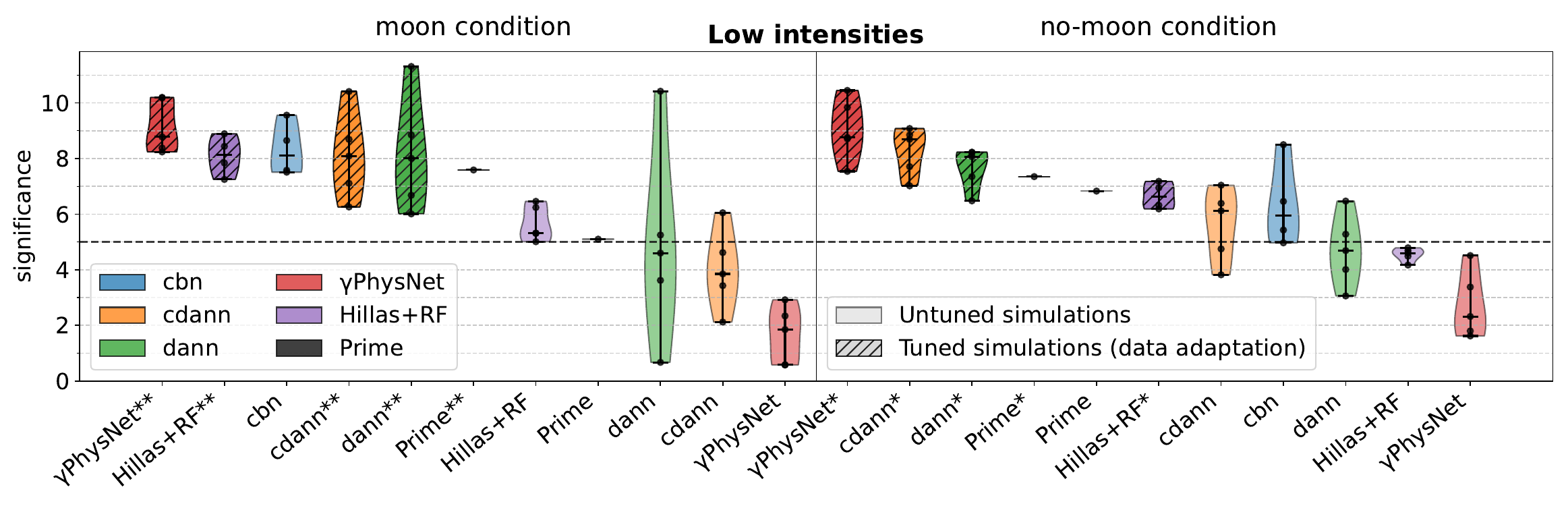}
    \end{minipage}
\caption{Significance obtained from data reconstructed by the different
algorithms, for the \textit{all intensities} (top) and \textit{low intensities} (bottom) bins defined in Section \ref{sec:pipeline}, under moonlight (left) and no-moonlight (right) observation conditions. Each violin shows the kernel density estimate of the significance over the seeds of a given experiment; the individual seeds are overlaid as black points and the horizontal bar marks their mean. Colours identify the reconstruction method and the hatching indicates that the
training simulations were tuned by data adaptation, the corresponding asterisks in the labels denoting the observation condition to which the noise was matched: one asterisk for no moonlight, two for moonlight. Labels without an asterisk correspond to untuned training simulations, except for the $\gamma$-PhysNet-CBN, which is trained on simulations with randomly sampled NSB levels and instead receives the measured level $\lambda$ as a conditioning input at inference (Section \ref{sec:cbn_inference}). Experiments are ordered by decreasing mean significance. The $\gamma$-PhysNet-Prime was trained with a single seed, so its distribution reduces to a point. The dashed line marks the $5\sigma$ detection threshold.}
\label{fig:sign_plots}
\end{figure}

In this section we analyze the performances obtained on Crab observation with the standard method (Hillas+RF) and with our deep learning methods ($\gamma$-PhysNet, $\gamma$-PhysNet-DANN, $\gamma$-PhysNet-CDANN, $\gamma$-PhysNet-CBN and $\gamma$-PhysNet-Prime). The Figure \ref{fig:sign_plots} show the significance as the figure of merit described in section \ref{sec:figofmerit} and applied to data reconstructed by the different algorithms, for both moonlight (left) and no-moonlight (right) samples of observation conditions described in section \ref{sec:dataset}. 
Model names carry a suffix indicating the NSB level of the training simulations. No suffix means untuned simulations, i.e. the intrinsic NSB level $\lambda_{MC}$ only. One asterisk (*) means simulations tuned by data adaptation to the NSB measured in the no-moonlight runs (6894, 6895), as indicated in table \ref{tab:dataset}. Two asterisks (**) means simulations tuned to the moonlight runs (6892, 6893). The $\gamma$-PhysNet-CBN carries no asterisk because it is trained on simulations with randomly sampled NSB levels and instead receives the measured level $\lambda$ as a conditioning input at inference (Section \ref{sec:cbn_inference}).

\subsubsection{Performances of deep learning algorithms vs Hillas+RF}

Figure \ref{fig:sign_plots} top panel shows that, over the full intensity range, the source is detected with similar significance by both Hillas+RF** and $\gamma$-PhysNet**. Under moonlight conditions (high NSB), Hillas+RF** achieves slightly higher significance, whereas under no-moonlight conditions, $\gamma$-PhysNet* trained on tuned simulations performs marginally better.
As also illustrated in Figure \ref{fig:sign_plots} bottom panel, $\gamma$-PhysNet shows a clear advantage in the low-intensity range for both observation conditions, where its performance exceeds that of Hillas+RF when they are trained on tuned simulations.

In this low-intensity regime, when training includes data adaptation, the UDA, CBN, and Hillas+RF algorithms yield comparable detection performance under moonlight, while the UDA models reach higher significance in no-moonlight data. Without data adaptation, however, the UDA model performs at best comparably to Hillas+RF under moonlight, and only marginally better without.

The significance, as figure of merit, highlights that deep learning models with data adaptation deliver higher significance at low intensity, under both moonlight and no-moonlight conditions. This suggests that they achieve the most realistic reconstruction of event properties at low energies.

\subsubsection{Performances of \texorpdfstring{$\gamma$}{gamma}-PhysNet baseline vs UDA and CBN models}

The baseline $\gamma$-PhysNet coupled with data adaptation outperforms all the methods introduced in this work. This holds in each of the six combinations of intensity bin and observation condition. The margin is modest, between $0.79\sigma$ and $2.12\sigma$ over the best competitor of each combination, so no single comparison would be conclusive on its own; it is the consistency of the direction across six independent comparisons that makes the result robust. The closest competitors differ by condition: the $\gamma$-PhysNet-CBN in the low-intensity moonlight bin, at $8.32\sigma$ against $9.16\sigma$, and the $\gamma$-PhysNet-CDANN without moonlight, at $8.27\sigma$ against $9.06\sigma$. None of the three approaches proposed here therefore recovers, on real observations, the performance obtained by simply tuning the training simulations.

\subsubsection{Performances of the \texorpdfstring{$\gamma$}{gamma}-PhysNet-Prime}

$\gamma$-PhysNet-Prime appears to be the most robust deep learning model without data adaptation. 
Trained on untuned simulations, it reaches a significance at least as high as the UDA models trained on the same simulations in every combination of intensity bin and observation condition.
Over the full intensity range under moonlight, for instance, it reaches $14.1\sigma$, against $12.5\sigma$ for the $\gamma$-PhysNet-DANN and $11.6\sigma$ for the $\gamma$-PhysNet-CDANN.
Exposing the network to unlabeled real images during the MAE pre-training (Section \ref{sec:transformer_training}) appears at least as effective as adversarial alignment, and it avoids the convergence issues of the domain confusion task (Section \ref{sec:training_crab}). 
Data adaptation still improves the $\gamma$-PhysNet-Prime, from $14.1\sigma$ to $17.3\sigma$ in the same bin, but the tuned model stays below the baseline $\gamma$-PhysNet*.

As these results are somewhat limited by having a single seed, the relative lower performance of $\gamma$-PhysNet-Prime on tuned simulations would need to be further explored in a subsequent work; requiring an important amount of computation.

\subsubsection{The impact of data adaptation}

Figure \ref{fig:sign_plots} demonstrates the positive impact of data adaptation. The improvement is systematic: across the six combinations of intensity bin and observation condition, and for each of the five reconstruction methods, the mean significance obtained with tuned training simulations exceeds the one obtained with untuned simulations. This improvement concerns the absolute value of the significance and the robustness of the method shown by the lower variability across seeds as discussed in Section \ref{sec:variability}.
Its amplitude, however, is strongly method and energy-dependent. It is modest for Hillas+RF, from $16.35\sigma$ to $19.85\sigma$ in the all-intensity moonlight bin, and considerable for the deep learning models, the baseline $\gamma$-PhysNet rising from $7.62\sigma$ to $18.52\sigma$ in the same bin. This ordering is consistent with the sensitivity of the two families of methods to the NSB: the image cleaning applied upstream of Hillas+RF removes a large part of the background before the reconstruction, whereas the neural networks operate on the full images and are therefore directly exposed to the discrepancy.
This can determine whether a detection is obtained at all. In the low-intensity bin, only $15$ of the $42$ trainings performed on untuned simulations reach the $5\sigma$ threshold, against $40$ out of $40$ with data adaptation. The baseline $\gamma$-PhysNet is the clearest case: none of its ten untuned seeds detects the source, while all ten tuned seeds do, with a minimum of $7.54\sigma$.

Regarding the CBN-based model, which receives the measured NSB level as a conditioning input rather than through the training simulations, it significantly improves the performance of the baseline model but its performance is at best similar to the other deep learning algorithms trained on tuned simulations. 

Considering that both UDA and CBN-based approaches were originally designed to reduce the need for run-wise training by mitigating data discrepancies, the present results indicate that they do not fully achieve this goal. Although UDA models trained on tuned simulations reach performance levels similar to the baseline with data adaptation, they require substantially more computational time and resources.

\subsubsection{Variability across seeds\label{sec:variability}}

The variability across seeds is not evenly distributed among the methods.
Hillas+RF spans between $1.3\%$ to $11\%$ of relative dispersion in every intensity bin and observation condition, while the deep learning models (excluding $\gamma$-PhysNet-Prime) span $3\%$ to $72\%$. Hillas+RF always shows less variability than deep learning models.
$\gamma$-PhysNet-DANN is the most dispersed model in every configuration,
reaching $72\%$ in the low-intensity moonlight bin without data adaptation and still $25\%$ with it, and it also shows the largest spread of all tuned configurations over the full intensity range, from $14.65\sigma$ to $20.77\sigma$.

The dispersion of $gamma$-PhysNet-DANN can be interpreted as how well the adversarial adaptation works from one seed to another. In the low-intensity bin, and in both observation conditions, the seeds fall into two groups relative to the baseline $\gamma$-PhysNet. The lowest seeds yield a significance within the range obtained by the baseline $\gamma$-PhysNet trained on untuned simulations, as if no adaptation had taken place. The highest seeds improve on that baseline substantially, sometimes up to the level obtained with data adaptation. The outcome of the adversarial training with the same data and the same method therefore depends on the seed, ranging from no improvement to full recovery of the performance of data adaptation. As the best seed cannot be identified without knowing the true signal, this variability limits the use of $\gamma$-PhysNet-DANN on real observations.

This behaviour may follow from the nature of the DANN objective. The backbone and the domain classifier are optimised against each other, so the training does not minimise a single loss but seeks a saddle point. A possible explanation is that several configurations of the network suppress the domain signal equally well while retaining different amounts of gamma-hadron separation, and that the one reached depends on the random initialisation and on the order in which the mini-batches are presented. The effect persists when the models are trained on tuned simulations, even though the NSB discrepancy to be corrected is much smaller. This suggests that the instability comes at least partly from the adversarial optimisation itself, although other remaining differences between simulations and observations may also contribute.

The behaviour of the conditional variant supports this interpretation. The target sample is dominated by hadrons, whereas the simulated training set contains a large fraction of gammas. The domain classifier can therefore identify the domain of an event simply by reading its gamma-hadron score, without learning anything about the actual differences between simulated and observed images. Suppressing this signal amounts to pushing the simulated gammas towards the region of the feature space occupied by the hadrons, which degrades the separation the network is being trained to achieve. How far this degradation goes depends on the relative speed at which the domain classifier and the backbone learn, and hence on the seed. By excluding the simulated gammas from the domain loss, CDANN removes this spurious separation channel, and the dispersion decreases accordingly.

This instability is not visible in the metrics computed on simulations, which show no degradation for the seeds performing worst on real data. This is expected, since those metrics are evaluated in the source domain whereas the adversarial term acts on the alignment between domains. A seed may therefore keep its full discriminative power on simulations while mapping real images to a region of the feature space where this power is not preserved. Model selection based on simulations alone cannot identify which UDA seed will perform well on observations, which is a practical obstacle to the deployment of these methods.

\section{Conclusion} \label{sec:conclusion}
The present analysis performed on both simulated and real data reinforces the interest of deep learning methods for IACT event reconstruction. A strong hint of improved performance compared to standard machine learning is found, especially at low energies. This enhancement comes at the cost of higher sensitivity to simulation and real data discrepancies, notably to the NSB.

We have introduced several approaches to overcome these discrepancies, and compared them with data adaptation approaches and UDA. 

In the case of simulated data, the integration of CBN modules within $\gamma$-PhysNet effectively mitigated this sensitivity, enabling the model to maintain stable resolution metrics across varying NSB levels. Moreover, the $\gamma$-PhysNet-Prime exhibited competitive or superior performance to $\gamma$-PhysNet at all energies, confirming its potential to learn robust representations even from perturbed data.

Although UDA methods provide promising results in the controlled environment of simulated data, they fail to be as effective when applied on real observations. As a conclusion of this analysis, the vanilla architecture $\gamma$-PhysNet always achieves a comparable or better performance. This is especially the case at low energies, when trained on tuned simulations, without which fewer than half of the trainings performed in this study reach the detection threshold in the low-intensity bin. In comparison to UDA methods, $\gamma$-PhysNet also comes with reduced variability across training seeds. This variability persists even when the NSB discrepancy has been reduced by data adaptation, and may come from the adversarial formulation, which seeks a saddle point rather than a minimum. It implies that several
independent trainings are required before the performance of a UDA model on real data can be assessed.

Considering these results and the computational cost, the $\gamma$-PhysNet baseline coupled with data adaptation emerges as the most reliable and resource-efficient approach. Future work will focus on extending these studies to larger datasets to refine the statistical robustness of the conclusions and to apply the $\gamma$-PhysNet to other astrophysical sources.

\section*{Author contributions}
\textbf{Michaël Dell'aiera}: Conceptualization; Software; Formal analysis; Investigation; Methodology; Validation; Visualization; Writing - original draft; Writing – review \& editing;
\textbf{Cyann Plard}: Software; Formal analysis; Investigation; Methodology; Validation; Visualization; Writing - original draft; Writing – review \& editing;
\textbf{Sami Caroff}: Funding acquisition; Software; Methodology; Validation; Visualization; Writing – review \& editing;
\textbf{Alexandre Benoit}: Conceptualization; Supervision;
\textbf{Thomas Vuillaume}: Funding acquisition; Project administration; Resources; Conceptualization; Data Curation; Software; Methodology; Validation; Supervision; Visualization; Writing – review \& editing;


\section*{acknowledgments}
We thank Guillaume Grolleron for helpful discussions and valuable suggestions that improved the quality of this work. 
We gratefully acknowledge financial support from the agencies and organizations listed here: \url{https://purl.org/gammalearn/acknowledgements}, the funding from the French Programme d'investissements d'avenir through the Enigmass Labex, and feedback from CTAO members. CTAO gratefully acknowledges financial support the following agencies and organisations listed at \url{https://www.ctao.org/for-scientists/library/acknowledgments/}. This project has received funding from the European Union’s Horizon 2020 research and innovation program under grant agreement No 824064. This project is supported by the facilities offered by the Univ. Savoie Mont Blanc - CNRS/IN2P3 MUST computing center. This work made use of Gammapy \citep{gammapy:2023}, a community-developed Python package. The Gammapy team acknowledges all Gammapy past and current contributors, as well as all contributors of the main Gammapy dependency libraries: \hyperref[https://numpy.org/]{NumPy}, \hyperref[https://scipy.org/]{SciPy}, \hyperref[http://www.astropy.org]{Astropy}, \hyperref[https://astropy-regions.readthedocs.io/]{Astropy Regions}, \hyperref[https://scikit-hep.org/iminuit/]{iminuit}, \hyperref[https://matplotlib.org/]{Matplotlib}.

%

\vspace{5mm}


\software{\lstchain~\citep{lopez2022lstchain},
          \soft{ctapipe}~\citep{ctapipe-icrc-2023},
          \soft{gammapy}~\citep{gammapy:2023},
          \soft{GammaLearn}~\citep{gammalearn_zenodo_v014},
          \soft{gammascan}\footnote{\url{https://gitlab.in2p3.fr/gammalearn/gammana/crabdann}},
          \soft{BAccMod}~\citep{baccmod_zenodo-v0.2},
          \soft{dl1-data-handler}~\citep{kim2022dl1dh},
          \soft{{2026-gammalearn-lst1-crab-uda}~\citep{michael_dell_aiera_2026_zenodo}}
          }




\bibliography{sample631}{}
\bibliographystyle{aasjournal}



\end{document}